\documentclass[conference,letterpaper,10pt]{IEEEtran} \IEEEoverridecommandlockouts
\newif\ifextended
\extendedtrue
\providecommand{\PreprintID}{}
\usepackage{amsmath,amssymb,amsthm,mathtools,bm}
\usepackage{graphicx,cite,booktabs,etoolbox,balance,aliascnt,microtype}
\ifextended
  \usepackage{tikz}
  \usepackage[hidelinks]{hyperref}
\else
  \ifdefempty{\PreprintID}{%
    \providecommand{\href}[2]{#2}%
  }{\usepackage[hidelinks]{hyperref}}
\fi
\usepackage[noabbrev]{cleveref}

\long\def\symbolfootnote[#1]#2{\begingroup
  \def\thefootnote{\fnsymbol{footnote}}\footnote[#1]{#2}\endgroup}

\newtheorem{theorem}{Theorem}
\newaliascnt{lemma}{theorem}
\newtheorem{lemma}[lemma]{Lemma}
\aliascntresetthe{lemma}
\newaliascnt{proposition}{theorem}
\newtheorem{proposition}[proposition]{Proposition}
\aliascntresetthe{proposition}
\newaliascnt{corollary}{theorem}
\newtheorem{corollary}[corollary]{Corollary}
\aliascntresetthe{corollary}

\theoremstyle{definition}
\newtheorem{assumption}{Assumption}
\newaliascnt{remark}{theorem}

\aliascntresetthe{remark}
\theoremstyle{plain}

\crefname{theorem}{Theorem}{Theorems}
\crefname{lemma}{Lemma}{Lemmas}
\crefname{proposition}{Proposition}{Propositions}
\crefname{corollary}{Corollary}{Corollaries}
\crefname{assumption}{Assumption}{Assumptions}
\crefname{remark}{Remark}{Remarks}
\crefname{appendix}{Appendix}{Appendices}

\newcommand{\ConferenceAppendix}[1]{\cite[App.~\mbox{#1}]{zou_phase_transition_extended}}

\newcommand{\ProofAppendix}[2]{%
  \ifextended\hyperref[#1]{Appendix~\ref*{#1}}\else\ConferenceAppendix{#2}\fi}
\newcommand{\ProofSketch}[2]{Proof sketch \ifextended(full proof in \ProofAppendix{#1}{#2})\else\ConferenceAppendix{#2}\fi}
\newcommand{\LemmaNote}[1]{\ifextended\space(\Cref{#1})\fi}
\newcommand{\ProofNote}[1]{\ifextended\space(\hyperref[#1]{Appendix~\ref*{#1}})\fi}
\newcommand{\CostProofNumber}{A-C}

\newcommand{\E}{\mathbb{E}}
\newcommand{\R}{\mathbb{R}}
\newcommand{\dd}{\mathrm{d}}
\newcommand{\KL}{D_{\mathrm{KL}}}
\DeclareMathOperator{\Var}{Var}
\DeclareMathOperator{\Cov}{Cov}
\DeclareMathOperator{\supp}{supp}
\DeclareMathOperator{\Unif}{Unif}
\DeclareMathOperator{\sign}{sign}

\title{The First Phase Transition in\\
Rate-Distortion Theory with Bregman Losses:\\
Support Bifurcation Near Zero Rate}

\author{%
\IEEEauthorblockN{
Jiayang Zou\textsuperscript{1},
Tiancheng Shan\textsuperscript{2},
Luyao Fan\textsuperscript{2},
Jiayang Gao\textsuperscript{2},
and Jia Wang\textsuperscript{2}%
\thanks{Jiayang Zou and Tiancheng Shan are co-first authors.
Jia Wang is the corresponding author.}}
\IEEEauthorblockA{
\textsuperscript{1}Stanford University
\qquad
\textsuperscript{2}Shanghai Jiao Tong University\\
E-mail: jyangzou@stanford.edu,
\{earthstc, fanluyao, gjy0515, jiawang\}@sjtu.edu.cn}
}
\begin{document}
\maketitle

\providecommand{\ReviewUnit}[1]{#1}
\ExplSyntaxOn
\prop_new:N \g__pt_before_prop
\prop_new:N \g__pt_choices_prop
\prop_new:N \g__pt_earlier_prop
\NewDocumentCommand \ReviewBaseline {m} {
  \clist_map_inline:nn {#1} { \prop_gput:Nnn \g__pt_earlier_prop {##1} {1} }
}
\tl_new:N \g__pt_default_tl
\tl_new:N \l__pt_before_tl
\tl_new:N \l__pt_choice_tl
\NewDocumentCommand \ReviewOriginal {m +m}
  { \prop_gput:Nnn \g__pt_before_prop {#1} {#2} }
\NewDocumentCommand \ReviewDefault {m} {
  \str_case:nnF {#1} {
    {review}{\tl_gset:Nn \g__pt_default_tl {review}}
    {accept}{\tl_gset:Nn \g__pt_default_tl {accept}}
    {reject}{\tl_gset:Nn \g__pt_default_tl {reject}}
  }{\PackageError{review}{Unknown~mode~#1}{Use~review,~accept~or~reject.}}
}
\cs_new_protected:Npn \__pt_decide:nn #1#2 {
  \prop_if_in:NnF \g__pt_before_prop {#1}
    {\PackageError{review}{Unknown~edit~#1}{Check~review-decisions.tex.}}
  \prop_if_in:NnT \g__pt_choices_prop {#1}
    {\PackageError{review}{More~than~one~decision~for~#1}{Keep~one~choice~per~edit.}}
  \prop_gput:Nnn \g__pt_choices_prop {#1} {#2}
}
\NewDocumentCommand \ReviewAccept {m} {\clist_map_inline:nn {#1} {\__pt_decide:nn {##1}{accept}}}
\NewDocumentCommand \ReviewReject {m} {\clist_map_inline:nn {#1} {\__pt_decide:nn {##1}{reject}}}
\cs_new_protected:Npn \__pt_choose:n #1 {
  \prop_get:NnNF \g__pt_before_prop {#1} \l__pt_before_tl
    {\PackageError{review}{No~baseline~for~#1}{Check~review/previous.tex.}}
  \prop_get:NnNF \g__pt_choices_prop {#1} \l__pt_choice_tl
    {\prop_if_in:NnTF \g__pt_earlier_prop {#1}
        {\tl_set:Nn \l__pt_choice_tl {accept}}
        {\tl_set_eq:NN \l__pt_choice_tl \g__pt_default_tl}}
}
\NewDocumentCommand \ReviewText {m +m} {
  \__pt_choose:n {#1}
  \str_case:Vn \l__pt_choice_tl {
    {reject}{\tl_use:N \l__pt_before_tl}
    {accept}{#2}
    {review}{
      \cs_if_exist:NTF \ReviewOld {
        \str_case:nnF {#1} {{A1}{} {F1}{}} {\par\smallskip\noindent}
        \ReviewLabel{#1}
        \exp_args:NV \ReviewOld \l__pt_before_tl
        \tl_if_blank:nF {#2} {
          \str_if_eq:nnTF {#1}{F1} {\space} {\par\nobreak\noindent}
          \ReviewNew{#2}
        }
      } {#2}
    }
  }
}
\cs_new_protected:Npn \__pt_body:nnn #1#2#3 {
  \__pt_choose:n {#2}
  \str_case:Vn \l__pt_choice_tl {
    {reject}{\tl_use:N \l__pt_before_tl}
    {accept}{#3}
    {review}{
      \cs_if_exist:NTF \ReviewOld
        {\exp_args:NnV #1 {#2} \l__pt_before_tl {#3}}
        {#3}
    }
  }
}
\NewDocumentCommand \ReviewBlock {m +m} {
  \__pt_body:nnn \ReviewBlockPair {#1} {#2}
}
\NewDocumentCommand \ReviewInline {m +m} {
  \__pt_body:nnn \ReviewInlinePair {#1} {#2}
}
\ExplSyntaxOff


\ReviewDefault{accept}

\begin{abstract}
\ifdefined\StudentAwardApplication
THIS PAPER IS ELIGIBLE FOR THE STUDENT PAPER AWARD.
\par\noindent\looseness=-1\relax
\fi
We study the first phase transition of the optimal reconstruction distribution under Bregman losses.
For compactly supported scalar sources and a class of smooth, strictly convex generators, we characterize the critical multiplier by comparing the minimum information cost of a prescribed posterior mean with the corresponding reduction in distortion.
For a uniform source on a positive interval, we show that each beta-divergence yields a unique optimal reconstruction distribution with exactly two mass points at sufficiently low positive rates.
Under quadratic loss, the two points are equiprobable and approach the source mean symmetrically as the rate tends to zero.
For every other member of the family, one point approaches a location distinct from the mean and its probability vanishes.
We determine this location and the critical multiplier from a single scalar equation.
For a broader class of symmetric sources, we show how the two points can coalesce at the mean with arbitrary limiting probabilities as the rate tends to zero and the distortion measure approaches quadratic loss.
\end{abstract}

\section{Introduction}\label{sec:introduction}

Rate--distortion theory is concerned with the minimum rate required to represent a source subject to a prescribed distortion constraint.
For a memoryless source $X$ and a single-letter distortion measure, Shannon's rate--distortion theorem~\cite{shannon1959coding,cover2006elements} characterizes the minimum rate $R(D)$ as the infimum of the mutual information $I(X;Y)$ over all conditional distributions of the reconstruction $Y$ given $X$ for which the average distortion does not exceed $D$.
In the minimization, the distribution of $X$ is given, whereas the marginal distribution of $Y$ is left free to be optimized.
The marginal distribution of $Y$ induced by a minimizing channel is called an \emph{optimal reconstruction distribution}.\par
For a Gaussian source under squared-error distortion, the optimal reconstruction distribution is Gaussian at every finite positive rate~\cite{cover2006elements}.
Under the same distortion measure, Fix~\cite{fix1978squared} showed that for a scalar source with bounded support the optimal reconstruction distribution has finite support whenever both rate and distortion are positive.
Rose~\cite{rose_1994_mapping} subsequently related the discreteness of the optimal reconstruction distribution to the tightness of the Shannon lower bound (SLB).
A similar connection arises under Itakura--Saito distortion, which depends on the source and reconstruction values through their ratio~\cite{gray1980distortion,buzo1986quotient}.
For a uniform source on a positive interval, Watanabe~\cite{watanabe_2020_discrete_is} showed that the rate--distortion function lies strictly above the SLB and that the optimal reconstruction distribution is discrete.

\begin{figure*}[t]
 \centering
 \includegraphics[width=0.85\textwidth]{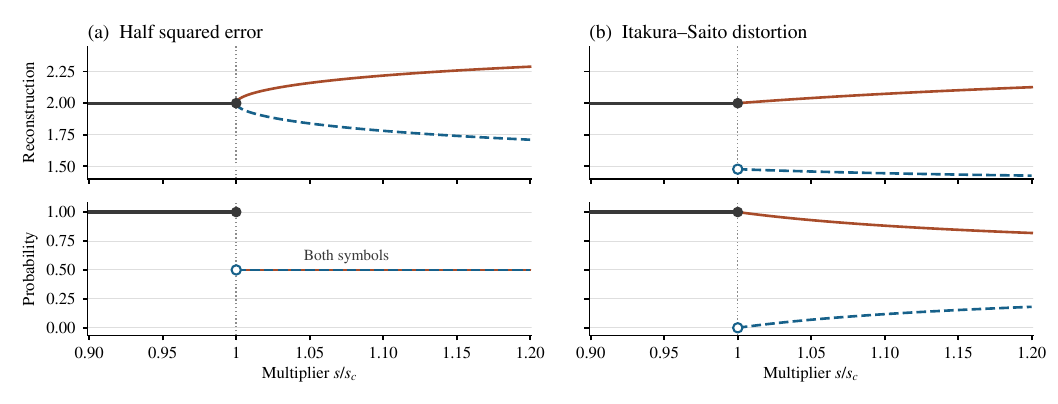}
 \caption{Optimal reconstruction values (top) and probabilities (bottom) for a source uniformly distributed on $[1,3]$, computed from the binary Gibbs equations.
The multiplier $s$ is normalized by its critical value $s_c$.
Above $s_c$, the dashed and solid curves correspond to the lower and upper reconstruction values, respectively.
At $s_c$, the filled circles indicate the source mean and its unit mass.
Open circles mark the right-hand limits that differ from these values.}
 \label{fig:first-branches}
\end{figure*}

Once discreteness is established, it remains to determine how the number of mass points, their locations, and their probabilities vary along the rate--distortion curve.
A convenient way to trace the curve is to minimize the sum of $I(X;Y)$ and $s$ times the average distortion~\cite{blahut1972computation,csiszar1974computation}.
At a point of differentiability, the Lagrange multiplier $s$ is the magnitude of the slope of the curve.
As $s$ increases, greater weight is placed on fidelity and new mass points may appear.
To characterize such a \emph{phase transition}~\cite{rose_1994_mapping}, one would like to determine when and where a new point appears and how its probability varies as $s$ increases past the critical value.\par
Anticipating a change in support is important in computing $R(D)$.
If Blahut's algorithm~\cite{blahut1972computation} is initialized at a solution for a slightly smaller multiplier, its multiplicative update can only redistribute probability among the original points.
On finite alphabets, convergence can slow down considerably near a change in support even if all initial probabilities are positive~\cite{agmon2021critical}.
Agmon~\cite{agmon2024root} used implicit differentiation to track the optimal channel between successive changes in support.\par
When the reconstruction alphabet is an interval, one must also locate the new point.
Numerical studies of uniform sources illustrate two possibilities.
Under squared-error distortion, Fix~\cite[Example~6.2, Table~6.1]{fix_1977_rate_distortion} observed two equiprobable points moving symmetrically apart from the mean as the rate increased from zero.
Under Itakura--Saito distortion, Watanabe~\cite[Sec.~4]{watanabe2024report} observed new points appearing at a positive distance from the existing support.

Rose~\cite[Sec.~IV-C]{rose_1994_mapping} distinguished the two mechanisms in his analysis of critical multipliers.
In \emph{mass splitting}, two points move continuously apart from a common location.
By perturbing two coincident points, Rose showed that for half squared error and rates in nats, splitting requires $s$ to equal the reciprocal of the conditional variance of $X$ given the original reconstruction value.
\ifextended
Deterministic annealing uses such perturbations to detect local splitting under squared error~\cite{rose1998deterministic} and Bregman losses~\cite{mavridis2023annealing}.
\fi\par
In \emph{mass growing}, a new point appears away from the existing support and its probability increases continuously from zero.
Rose~\cite[Sec.~VI]{rose_1994_mapping} suggested tracking stationary points of Blahut's multiplicative factor outside the support, leaving open how to predict the critical multiplier and the location of the new point.

The first phase transition, as the rate increases from zero, allows us to compare entry locations under different losses while keeping the initial support fixed.
Since $X$ and $Y$ are independent at zero rate, every Bregman loss with a strictly convex generator yields the same unique optimal reconstruction, the source mean~\cite{bregman1967relaxation,banerjee2005predictor,gneiting2011forecasts}.
Let $s_c$ denote the largest multiplier for which the constant reconstruction remains optimal.
Weak convergence to the point mass at the mean as $s$ decreases to $s_c$ is consistent with either mechanism, since a point away from the mean may carry vanishing probability.\par
One family of Bregman losses, the $\beta$-divergences, includes half squared error, generalized Kullback--Leibler divergence, and Itakura--Saito distortion~\cite{hennequin2011beta,fevotte2011algorithms}.
For a fixed uniform source on a positive interval, the loss varies smoothly with $\beta$ between the cases considered by Fix and Watanabe.
It remains to determine which values of $\beta$ lead to mass splitting and whether the limiting probabilities of the reconstruction points vary continuously with $\beta$.

Comparing possible entry locations requires quantifying both the reduction in distortion and its information cost.
Under a Bregman loss, reporting the posterior mean of $X$ given $Y$ minimizes the conditional expected loss~\cite{banerjee2005predictor}.
The reduction relative to reporting the source mean is the Bregman divergence from the posterior mean to the source mean~\cite{banerjee2005clustering}.
Since $I(X;Y)$ is the average relative entropy of the posterior distribution with respect to the source distribution, it is natural to minimize relative entropy subject to a prescribed posterior mean~\cite{csiszar1975geometry,csiszar2003projections}.
For a given source and posterior mean, only the reduction in distortion depends on the choice of Bregman loss.\par

In this paper, we characterize $s_c$ for compactly supported scalar sources under a class of Bregman losses.
We express $s_c$ as the infimum of the information cost per unit reduction in distortion over all posterior means distinct from the source mean.
A third-order expansion at the mean yields a sufficient condition for $s_c$ to lie strictly below the local splitting threshold.
For a uniform source on a positive interval and each fixed $\beta$, we prove that the optimal reconstruction distribution is unique and has exactly two mass points for all $s$ sufficiently close to $s_c$ from above.
Quadratic loss leads to a symmetric split with equal probabilities, whereas every other $\beta$-divergence leads to mass growing, as illustrated in Fig.~\ref{fig:first-branches}.
For mass growing, a single scalar equation determines both $s_c$ and the limiting location of the new point.
Finally, for a broader class of symmetric sources, we show how the two points can coalesce at the mean with any prescribed limiting probabilities as the rate vanishes and the loss approaches half squared error.\par
The remainder of this paper is organized as follows.
Section~\ref{sec:threshold} formulates the problem and characterizes the first critical multiplier.
In Section~\ref{sec:beta-family}, we study the first transition for uniform sources under $\beta$-divergences.
Section~\ref{sec:joint-limit} analyzes the joint limit and derives a uniform low-rate expansion of $R(D)$.
We conclude in Section~\ref{sec:discussion} by discussing possible extensions.

\section{The First Critical Multiplier}
\label{sec:threshold}\label{sec:model}

Let $X\sim\mu$ be a scalar source and $W=P_{Y\mid X}$ a reconstruction channel. We consider the Bregman loss~\cite{bregman1967relaxation}
\[
 d_\phi(x,y)=\phi(x)-\phi(y)-\phi'(y)(x-y).
\]

\subsection{The Zero-Rate Reconstruction and the Contact Criterion}

\begin{assumption}\label{ass:source-loss}
The source has mean $m$, variance $V>0$ and compact support with convex hull $S=[a,b]$. The reconstruction interval contains $S$. We assume $\phi''>0$ throughout the interval and $\phi\in C^4$ near $S$.
\end{assumption}

Since $\partial_y d_\phi(x,y)=\phi''(y)(y-x)$, projection onto $S$ reduces the loss for every $y\notin S$ and cannot increase mutual information. We therefore restrict $Y$ to $S$ and define, in nats,
\begin{align}
 R(D)&=\min_{W:\,\E d_\phi(X,Y)\le D} I(X;Y),\quad D\ge0,\label{eq:rd}\\
 L(s)&=\min_W\{I(X;Y)+s\,\E d_\phi(X,Y)\},\quad s>0.
 \label{eq:lagrangian}
\end{align}
Compactness and lower semicontinuity ensure attainment~\cite[Th.~2.2]{csiszar1974extremum}. Finite quantizers give $R(D)<\infty$ for $D>0$, and strict convexity gives $R(0)=I(X;X)$. For noncompact alphabets, see~\cite[Ths.~2 and~4]{zou_fan_gao_wang_2026_noncompact}.

At zero rate, independence of $X$ and $Y$ and the identity $\E d_\phi(X,y)=\E\phi(X)-\phi(m)+d_\phi(m,y)$ give the minimum distortion $D_{\max}:=\E d_\phi(X,m)=\E\phi(X)-\phi(m)$, attained only by $Y=m$~\cite{gneiting2011forecasts}. Conditioning gives the saving at positive rates.

\begin{lemma}\label{lem:posterior-mean}
Every minimizer of \eqref{eq:lagrangian} satisfies
\begin{equation}
 \E[X\mid Y]=Y,\qquad
 D_{\max}-\E d_\phi(X,Y)=\E d_\phi(Y,m).
 \label{eq:endpoint-saving}
\end{equation}
\end{lemma}
\begin{proof}
For $U=\E[X\mid Y]$ and any $T=g(Y)$ in $S$, conditioning gives $\E d_\phi(X,T)=\E d_\phi(X,U)+\E d_\phi(U,T)$~\cite{banerjee2005predictor,banerjee2005clustering}. With $T=Y$, optimality forces $\E d_\phi(U,Y)=0$ since $I(X;U)\le I(X;Y)$ and $s>0$. Thus $Y=U$ almost surely by strict convexity. Taking $T=m$ gives the second identity.
\end{proof}

To test optimality of the point mass $\delta_m$ and other laws $Q$ on $S$, define the normalizing factor and contact function
\begin{align}
 Z_{s,Q}(x)&=\int_S e^{-s d_\phi(x,y)}Q(\dd y),\label{eq:output}\\
 c_{s,Q}(y)&=\E\left[\frac{e^{-s d_\phi(X,y)}}{Z_{s,Q}(X)}\right].
 \label{eq:contact}
\end{align}
Here $c_{s,Q}$ is Blahut's multiplicative factor~\cite{blahut1972computation,csiszar1974computation,cyranski1981general}.

\begin{lemma}\label{lem:output-contact}
Let $J_s(Q)=-\E\log Z_{s,Q}(X)$. Then $L(s)=\min_Q J_s(Q)$, and the minimizers are exactly the optimal output laws for \eqref{eq:lagrangian}, characterized by
\begin{equation}
 c_{s,Q}(y)\le1\quad\text{for all }y\in S.\label{eq:kkt}
\end{equation}
For optimal $Q$, equality holds on its support $\supp Q$, and the optimal channel is $W_Q(\dd y\mid x)=e^{-s d_\phi(x,y)}Q(\dd y)/Z_{s,Q}(x)$.
\end{lemma}
\begin{proof}[\ProofSketch{app:gibbs-channel}{A-A}]
The chain rule for relative entropy $\KL$ gives $I(X;Y)=\min_Q\E_X\KL(W(\cdot\mid X)\|Q)$. Adding the distortion penalty and minimizing over $W$ gives $J_s(Q)$ at the Gibbs channel $W_Q$. By convexity, $Q$ minimizes $J_s$ exactly when the derivative $1-\int c_{s,Q}\,\dd P$ toward each law $P$ is nonnegative, equivalently \eqref{eq:kkt}. Continuity and $\int c_{s,Q}\,\dd Q=1$ give equality on $\supp Q$.
\end{proof}

The contact criterion extends Fix's finite-support result for squared error~\cite{fix1978squared} to analytic generators.

\begin{proposition}[Proof in \ProofAppendix{app:finite-support}{A-B}]\label{prop:finite-support}
If $\phi$ in \Cref{ass:source-loss} is real analytic on a neighborhood of $S$, then for any $s>0$ and optimal $Q$, $\{y\in S:c_{s,Q}(y)=1\}$ is finite, and so is $\supp Q$.
\end{proposition}

\subsection{Information Cost and the First Critical Multiplier}

Reporting a posterior mean $u$ saves $B(u):=d_\phi(u,m)$ relative to reporting $m$. Since $I(X;Y)=\E_Y\KL(P_{X\mid Y}\|\mu)$, we seek the least relative entropy among laws $\nu$ on $S$ of mean $u$~\cite{csiszar1975geometry,csiszar2003projections}.

\begin{lemma}\label{lem:posterior-cost}
Let $\Lambda(t)=\log\E e^{tX}$. For $u\in S$,
\begin{equation}
 \Lambda^*(u):=\sup_{t\in\R}\{tu-\Lambda(t)\}
 =\inf_{\nu:\,\E_\nu X=u}\KL(\nu\|\mu).
 \label{eq:posterior-cost}
\end{equation}
For $a<u<b$, the unique minimizer is the exponential tilt $\mu^{(t)}(\dd x)=e^{tx-\Lambda(t)}\mu(\dd x)$ with $\Lambda'(t)=u$. At either endpoint $e$, $\Lambda^*(e)=-\log\mu(\{e\})$.
\end{lemma}
\begin{proof}[\ProofSketch{app:posterior-cost}{\CostProofNumber}]
For feasible $\nu$, $\KL(\nu\|\mu)=\KL(\nu\|\mu^{(t)})+tu-\Lambda(t)$. Since $\Lambda''(t)$ is the positive tilted variance and the tilts concentrate at the endpoints as $t\to\pm\infty$, exactly one tilt attains each interior mean and gives equality. At an endpoint only $\delta_e$ is feasible, and $\E e^{t(X-e)}\to\mu(\{e\})$ as $t\to-\infty$ at $a$ or $t\to+\infty$ at $b$.
\end{proof}

We call a point of equality in \eqref{eq:kkt} a \emph{contact}. For $c_s:=c_{s,\delta_m}$, the contact test compares the Cram\'er transform $\Lambda^*(u)$ with the weighted saving $sB(u)$.

\begin{theorem}\label{thm:bregman-criterion}
Under \Cref{ass:source-loss}, $Y=m$ minimizes \eqref{eq:lagrangian} exactly when $0<s\le s_c$, where
\begin{equation}
 s_c=\inf_{u\in S\setminus\{m\}}\frac{\Lambda^*(u)}{B(u)}
     =-R'_-(D_{\max}),\qquad 0<s_c\le s_{\mathrm{loc}}
 \label{eq:global-threshold}
\end{equation}
and $s_{\mathrm{loc}}=1/[V\phi''(m)]$. At $s_c$, the contacts of $\delta_m$ are precisely the $u$ satisfying $\Lambda^*(u)=s_c B(u)$.
\end{theorem}
\begin{proof}[\ProofSketch{app:critical-multiplier}{B-A}]
By the Gibbs variational formula, $\log c_s(y)$ is the supremum of
$s\,\E_\nu[B(X)-d_\phi(X,y)]-\KL(\nu\|\mu)$
over laws $\nu$ on $S$. Since the loss difference is affine in $X$, minimizing relative entropy at fixed $u=\E_\nu X$ gives
\begin{equation}
 \log c_s(y)=\max_{u\in S}
 \{sB(u)-\Lambda^*(u)-s d_\phi(u,y)\}.
 \label{eq:bregman-contact}
\end{equation}
For each $u$, the penalty $s d_\phi(u,y)$ vanishes only at $y=u$. Thus \eqref{eq:kkt} holds exactly when $sB\le\Lambda^*$ on $S$, with contacts precisely where equality holds.

Since $(\Lambda^*)''(m)=1/V$ and $B''(m)=\phi''(m)$, the ratio extends to $m$ with value $s_{\mathrm{loc}}$. The extension is positive and lower semicontinuous on compact $S$, so $s_c>0$.

Finally, $L(s)=\inf_{D\ge0}[R(D)+sD]$ equals $sD_{\max}$ exactly when $s\le R(D)/(D_{\max}-D)$ for all $0\le D<D_{\max}$. By convexity, the infimum of these ratios is the negative left derivative of $R$ at $D_{\max}$.
\end{proof}

For half squared error, convex duality in \eqref{eq:global-threshold} gives $1/s_c=\sup_{t\ne0}2\log\E e^{t(X-m)}/t^2$, the optimal sub-Gaussian proxy variance~\cite{arbel2020strict}.

Since $c_s'(m)=0$ and $c_s''(m)=s\phi''(m)[sV\phi''(m)-1]$, $m$ is a strict local maximum for $s<s_{\mathrm{loc}}$. A cubic test detects earlier contacts.

\begin{proposition}\label{prop:bregman-separated}
Under \Cref{ass:source-loss}, let $\kappa_3=\E[(X-m)^3]$. If $\kappa_3/V^2+\phi'''(m)/\phi''(m)\ne0$, then $s_c<s_{\mathrm{loc}}$ and a contact distinct from $m$ exists at $s_c$. If there is exactly one such contact, $\delta_m$ is uniquely optimal at $s_c$.
\end{proposition}
\begin{proof}[\ProofSketch{app:separated-contact}{B-B}]
Inverting $\Lambda'(t)=m+h$ gives $t=(\Lambda^*)'(m+h)=h/V-\kappa_3h^2/(2V^3)+O(h^3)$. Integration and Taylor expansion of $B$ give
\begin{equation}
 \frac{\Lambda^*(m+h)}{s_{\mathrm{loc}}B(m+h)}
 =1-\frac{h}{3}\left(\frac{\kappa_3}{V^2}
            +\frac{\phi'''(m)}{\phi''(m)}\right)+O(h^2).
 \label{app:br-eq-local-expansion}
\end{equation}
For small $h$ with the sign of the sum in parentheses, the ratio falls below one, so it is minimized away from $m$. At $s_c$ every optimal $Y$ satisfies
$I(X;Y)=s_c\E B(Y)\ge\E\Lambda^*(Y)\ge s_c\E B(Y)$
by \eqref{eq:endpoint-saving} and \eqref{eq:posterior-cost}. Equality forces $Y$ to lie in the contact set. If it consists of $m$ and one other point, $\E Y=m$ forces $Y=m$ almost surely. For $s<s_c$, only $m$ can carry mass.
\end{proof}
\ifextended
For sources with at least three support points, \Cref{prop:threshold-law-unique} in Appendix~\ref{app:threshold-uniqueness} gives uniqueness at $s_c$ even when several contacts lie away from $m$.
\fi

\section{The First Transition for a Uniform Source}
\label{sec:beta-family}

We now use the critical contacts to locate the support just above $s_c$. Let $X\sim\Unif[m-A,m+A]$ with $A>0$, so $V=A^2/3$. The $\beta$-divergence $d_\beta$ has a generator satisfying $\phi_\beta''(x)=x^{\beta-2}$ on $(0,\infty)$~\cite{hennequin2011beta,fevotte2011algorithms}. The cases $\beta=0,1,2$ give Itakura--Saito distortion, generalized Kullback--Leibler divergence and half squared error, respectively. We assume $m>A$ except at $\beta=2$, where $m$ is arbitrary.
\ifextended
For a source on an arbitrary interval $[a,b]$, one can use the shifted loss $d_\beta(x-c,y-c)$ with $c<a$. The change of variables $(X,Y)\mapsto(X-c,Y-c)$ reduces the problem to the positive interval $[a-c,b-c]$ and preserves mutual information.
\fi

\subsection{The Critical Multiplier and the Entry Location}

For $\beta\ne2$, $\kappa_3=0$ and $\phi_\beta'''(m)/\phi_\beta''(m)=(\beta-2)/m$, so \Cref{prop:bregman-separated} guarantees a contact away from $m$. To locate it, we parametrize the interior of $S$ by the tilted mean $z(t):=\E_{\mu^{(t)}}X=\Lambda'(t)$ in \Cref{lem:posterior-cost}. We have $z(0)=m$ and, for $t\ne0$,
\[
 \Lambda(t)=mt+\log\frac{\sinh(At)}{At},\quad
 z(t)=m+A\coth(At)-\frac1t.
\]

\begin{theorem}\label{thm:beta-family}
For each $\beta\in\R$, the optimal law $Q_s$ is unique on some interval $[s_c,s_c+\eta_\beta)$ with $\eta_\beta>0$. It equals $\delta_m$ at $s_c$ and has exactly two mass points for $s_c<s<s_c+\eta_\beta$.

If $\beta=2$, then $s_c=s_{\mathrm{loc}}=3/A^2$. The two points $m\pm h_s$ are equiprobable, with $h_s>0$ and $h_s\to0$ as $s\downarrow s_c$.

If $\beta\ne2$, the points converge to $m$ and $z_\beta=z(t_\beta)$ as $s\downarrow s_c$, where $t_\beta$ is the unique solution with $t(\beta-2)>0$ of
\begin{equation}
 \frac{\Lambda(t)}{t}
 =\frac{\displaystyle\int_m^{z(t)}x^{\beta-1}\,\dd x}
        {\displaystyle\int_m^{z(t)}x^{\beta-2}\,\dd x}.
 \label{eq:beta-entry-root}
\end{equation}
Then $s_c=t_\beta/\int_m^{z_\beta}x^{\beta-2}\,\dd x<s_{\mathrm{loc}}=m^{2-\beta}/V$ and $\sign(z_\beta-m)=\sign(\beta-2)$. The point approaching $z_\beta$ has probability $w=w(s)=\gamma_\beta(s-s_c)+O((s-s_c)^2)$, where
\[
 \gamma_\beta=\frac{d_\beta(z_\beta,m)}
 {e^{\Lambda(2t_\beta)-2\Lambda(t_\beta)}-1-s_c m^{\beta-2}(z_\beta-m)^2}>0.
\]
\end{theorem}

\begin{proof}[\ProofSketch{app:br-global}{C}]
For $\beta\ne2$ and $0<r<A$, the costs at $m\pm r$ agree by symmetry, while monotonicity of $\phi_\beta''$ gives a larger saving on the side $(z-m)(\beta-2)>0$. Since $s_c<s_{\mathrm{loc}}$ and endpoint costs are infinite, $\Lambda^*(z)/d_\beta(z,m)$ attains its minimum there at an interior point, its only stationary point on that side\LemmaNote{lem:critical-uniform-contacts}. On this side $(\Lambda^*)''/B''$ decreases then increases as $|z-m|$ grows. At a stationary value $k$, $\Lambda^*-kB$ has double zeros at $m$ and the stationary point. Rolle's theorem forces two intervening roots of $(\Lambda^*)''/B''=k$, hence a strict minimum. Tangency at $z=z(t)$ gives
\[
 tz-\Lambda(t)=s_c d_\beta(z,m),\qquad
 t=s_c\int_m^z x^{\beta-2}\,\dd x.
\]
Using $d_\beta(z,m)=\int_m^z(z-x)x^{\beta-2}\,\dd x$ gives \eqref{eq:beta-entry-root}.

For $\beta=2$, $\sinh x/x<e^{x^2/6}$ for $x\ne0$ gives $c_{1/V}(y)<1$ off $m$, so $s_c=1/V$. In either case the mean constraint forces $Q_{s_c}=\delta_m$. By compactness and continuity of $J_s$, any optimal $Q_s$ satisfies $Q_s\rightharpoonup\delta_m$ as $s\downarrow s_c$, where $\rightharpoonup$ denotes weak convergence. To locate even a point of vanishing mass, we use uniform convergence of $c_{s,Q_s}$ and its first four derivatives to those of $c_{s_c}$\LemmaNote{lem:optimal-contact-stability}.

Outside small disjoint intervals about the critical contacts, $c_{s_c}$ is bounded away from one, confining the support to these intervals. For $\beta\ne2$, strict negativity of $c_{s_c}''$ at both contacts persists on the intervals, allowing at most one maximizer in each. For $\beta=2$ the fourth derivative stays negative near $m$. Three maxima there would give five zeros of the first derivative, one at each maximum and one in each gap by Rolle's theorem, forcing a zero of the fourth derivative.

By \eqref{eq:endpoint-saving} the only possible singleton is $\delta_m$, suboptimal above $s_c$. Hence there are two points, one near each contact for $\beta\ne2$. Distinct supports would give an optimal mixture with at least three points by convexity of $J_s$. The mean fixes the weights, so the law is unique. For $\beta=2$, reflection preserves optimality and thus forces a symmetric pair.

For $\beta\ne2$, weak convergence forces $w\to0$. The mean leaves two unknowns, the entering location and $w$. At that location $c_{s,Q_s}=1$ and $c_{s,Q_s}'=0$, so the Jacobian in mass and location is triangular at $w=0$, where the law reduces to $\delta_m$. Its diagonal entries are minus the denominator of $\gamma_\beta$ and $c_{s_c}''(z_\beta)$, both negative. The analytic implicit function theorem then gives the branch, and differentiation yields $\gamma_\beta$\LemmaNote{lem:entering-mass-slope}.
\ifextended
The exponential term in its denominator comes from the critical tilt. Its density relative to $\mu$ is $R_0=e^{t_\beta X-\Lambda(t_\beta)}$, with $\E R_0^2=e^{\Lambda(2t_\beta)-2\Lambda(t_\beta)}$. Since $\Cov(X,R_0)=z_\beta-m$, Cauchy--Schwarz gives $\Var(R_0)\ge (z_\beta-m)^2/V$, and $s_c m^{\beta-2}<1/V$ makes the denominator positive.
\fi
\end{proof}

\ifextended
In \Cref{tab:first-locations}, the new point enters below $m=2$ at $z_0\simeq1.47712$ for Itakura--Saito distortion and above $m$ at $z_3\simeq2.25054$ for $\beta=3$. On each positive interval, $|z_\beta-m|$ increases and $s_c/s_{\mathrm{loc}}$ decreases strictly as $\beta$ moves away from two in either direction (\Cref{prop:entry-distance-monotonicity} in Appendix~\ref{app:entry-monotonicity}).
\fi

\subsection{The Low-Rate Expansion for a Fixed Loss}
\label{sec:critical-motion}\label{sec:comparison}

\begin{table}[t]
\centering
\caption{First phase transition for $X\sim\Unif[1,3]$. For $\beta\ne 2$, $z_\beta$ and $w\approx\gamma_\beta(s-s_c)$ give initial values for the two-point equations near $s_c$.}
\label{tab:first-locations}
\begin{tabular}{@{}crrrr@{}}
\toprule
$\beta$ & $s_c$ & $s_{\mathrm{loc}}$ & $z_\beta$ & $\gamma_\beta$\\
\midrule
$0$ & $10.84110$ & $12.0$ & $1.47712$ & $0.15864$\\
$1$ & $5.85440$ & $6.0$ & $1.71653$ & $1.14529$\\
$2$ & $3.00000$ & $3.0$ & \multicolumn{2}{c}{symmetric split at $m=2$}\\
$3$ & $1.46811$ & $1.5$ & $2.25054$ & $5.66438$\\
\bottomrule
\end{tabular}
\end{table}

To relate the slopes in \Cref{tab:first-locations} to the rate, let $D(s)$ be the optimal distortion in \eqref{eq:lagrangian} and $\Delta=D_{\max}-D$. For fixed $\beta\ne2$,
\ifextended
the locations are $z_\beta+O(w)$ and $m+O(w)$ by \Cref{lem:entering-mass-slope}.
\fi
Since $d_\beta(\cdot,m)$ has a quadratic zero at $m$, only the entering point contributes to first order in \eqref{eq:endpoint-saving}. With $\alpha_\beta=d_\beta(z_\beta,m)$ we obtain
\[
 D_{\max}-D(s)=\alpha_\beta w+O(w^2)
 =\alpha_\beta\gamma_\beta(s-s_c)+O((s-s_c)^2).
\]
The analytic inverse $s(\Delta)$ gives a supporting slope of $R(D_{\max}-\Delta)$ by \eqref{eq:lagrangian}. Continuity makes this slope the derivative in $\Delta$, so integration gives
\begin{equation}
 R(D_{\max}-\Delta)=s_c\Delta+
 \frac{\Delta^2}{2\alpha_\beta\gamma_\beta}+O(\Delta^3).
 \label{eq:endpoint-separated}
\end{equation}
For $\beta=2$, both points contribute equally to $\Delta=h_s^2/2$ at $D=D(s)$. With $Z=X-m$, the Gibbs probability of $m+h_s$ given $X$ is $[1+\tanh(sh_sZ)]/2$. The posterior mean condition then gives $h_s=\E[Z\tanh(sh_sZ)]$. Expanding $\tanh$ yields $h_s^2=5A^4(s-s_c)/27+O((s-s_c)^2)$, so $R(D_{\max}-\Delta)=3\Delta/A^2+27\Delta^2/(5A^4)+O(\Delta^3)$\ProofNote{app:entry-and-branch-computation}.

\section{The Joint Limit Near Quadratic Loss}
\label{sec:joint-limit}

As $s\downarrow s_c$, the smaller mass tends to $0$ for $\beta\ne2$ and equals $1/2$ for $\beta=2$. To explain the jump and find the limit of $\alpha_\beta\gamma_\beta$, we let $\epsilon=\beta-2$ and $\tau=s-s_c(\beta)$ tend to zero together for a broader class of sources.
\ifextended
The rate $R$ and the zero-rate distortion $D_{\max}$ depend on $\beta$ throughout this section.
\fi

\subsection{The Support Near the Quadratic Threshold}

\begin{assumption}\label{ass:symmetric-subgaussian}
The support has convex hull $[m-A,m+A]$ with $0<A<m$, and $Z=X-m$ is symmetric about zero. With $\mu_4=\E Z^4$, assume $\kappa_4=\mu_4-3V^2<0$ and $\log\E e^{tZ}<Vt^2/2$ for all $t\ne0$.
\end{assumption}

At $\beta=2$, the exponential moment bound gives $s_c=1/V$ with sole contact $m$, while $\kappa_4<0$ gives $c_{s_c}^{(4)}(m)<0$. Uniform sources on positive intervals satisfy both conditions~\cite{marchal2017subgaussianity,arbel2020strict}.
\ifextended
For a symmetric source with $\kappa_4<0$, the exponential moment bound follows from $|Z|\le\sqrt{5V}$ almost surely, as shown in \ProofAppendix{app:joint-contact}{D-A}.
\fi

As two points $m+h_\pm$ coalesce at $m$, their probabilities $p_\pm$ depend on a ratio of vanishing displacements. For $h_-<0<h_+$, let $u=h_-+h_+$ and $v=-h_-h_+$. The quadratic formula and the mean constraint give
\[
 h_\pm=\frac{u\pm\sqrt{u^2+4v}}2,\qquad
 p_\pm=\frac12\left(1\mp\frac{u}{\sqrt{u^2+4v}}\right).
\]

\begin{theorem}\label{thm:joint-limit}
Under \Cref{ass:symmetric-subgaussian}, the optimal law is unique in a neighborhood of $(\epsilon,\tau)=(0,0)$. It equals $\delta_m$ for $\tau\le0$ and has exactly two mass points for $\tau>0$, with
\begin{equation}
 u=\epsilon\,a(\epsilon,\tau),\qquad
 v=\tau\,b(\epsilon,\tau),
 \label{eq:joint-factors}
\end{equation}
where $a,b$ are positive real-analytic functions near the origin with $a(0,0)=d_*=-2V^3/(m\kappa_4)$ and $b(0,0)=b_*=3V^4/\mu_4$.
\end{theorem}
\begin{proof}[\ProofSketch{app:joint-branch}{D}]
For small $\epsilon\ne0$, minimizing the ratio in \eqref{eq:global-threshold} gives a unique contact $m+h_\epsilon$ away from $m$, with $h_\epsilon=d_*\epsilon+O(\epsilon^2)$\LemmaNote{lem:joint-critical-expansion}. Thus $\delta_m$ is uniquely optimal through the threshold. For $\tau>0$, joint continuity of the kernel and its first four $y$-derivatives makes the argument of \Cref{thm:beta-family} uniform in $\beta$, giving a unique pair approaching $m$\LemmaNote{lem:joint-support-scale}.

For such a pair, $H=Y-m$ satisfies $H^2=uH+v$ and $\E H=0$, so all moments of order at least two are polynomials in $u,v$ divisible by $v$. Averaging the Taylor series of the Gibbs kernel gives $J_s(Q)-J_s(\delta_m)=vG(u,v,\epsilon,\tau)$ with $G$ analytic. For $v>0$ the pair is interior, so $G_u=0$ and $G+vG_v=0$. Both equations hold at the origin with Jacobian $\operatorname{diag}(-\kappa_4/(12V^4),\mu_4/(6V^4))$ in $(u,v)$\LemmaNote{lem:joint-binary-objective}. Since the optimal coordinates tend to zero, they lie on the unique analytic branch given by the implicit function theorem.

Reflection gives $u(0,\tau)=0$. At $\tau=0$ we have $u^2G(u,0,\epsilon,0)=1-c_{s_c}(m+u)$. For $\epsilon\ne0$, the double zero at $h_\epsilon$ makes $(h_\epsilon,0)$ solve both equations. Thus $u(\epsilon,0)=h_\epsilon$ and $v(\epsilon,0)=0$, giving the factors in \eqref{eq:joint-factors}. Differentiating the second equation gives $b_*=-G_\tau(0)/(2G_v(0))$ with $G_\tau(0)=-1/2$.
\end{proof}

\subsection{Limiting Probabilities and a Uniform Low-Rate Expansion}

\begin{figure}[t]
 \centering
\includegraphics[width=0.88\columnwidth]{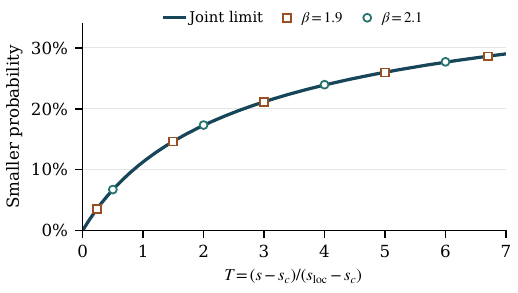}
 \caption{The smaller probability for a uniform source. The curve gives $F(2T/3)$. Markers show numerical solutions of the two-point Gibbs equations on $[1,3]$ for $\beta=1.9$ and $2.1$.}
 \label{fig:crossover-main}
\end{figure}

For $\tau>0$, $p_+-p_-=-\epsilon a/\sqrt{u^2+4v}$ with $a>0$, so the two points are equiprobable at $\epsilon=0$. For $\epsilon\ne0$, the less probable point lies above $m$ if $\epsilon>0$ and below $m$ if $\epsilon<0$, and its probability is
\begin{equation}
 w=F(4v/u^2),\qquad
 F(q)=\tfrac12[1-(1+q)^{-1/2}].
 \label{eq:joint-mass}
\end{equation}
As $(\epsilon,\tau)\to(0,0)$ with $\tau/\epsilon^2\to r\in[0,\infty]$, \eqref{eq:joint-factors} gives $w\to F(4b_*r/d_*^2)$, ranging from $F(0)=0$ to $F(\infty)=1/2$.
\ifextended
More precisely, Appendix~\ref{app:joint-paths} shows that for $q=4b_*\tau/(d_*^2\epsilon^2)$, $w=F(q)[1+O(|\epsilon|+\tau)]$ uniformly over all such paths. When $r=0$, $w\sim b_*\tau/(d_*^2\epsilon^2)$, and when $r=\infty$, $h_\pm\sim\pm\sqrt{b_*\tau}$. A first step above $s_c$ with $\tau\to0$ and $\tau/\epsilon^2\to\infty$ therefore gives nearly equal masses even for $\beta\ne2$.

The gap $s_{\mathrm{loc}}-s_c=V^2\epsilon^2/(3m^2|\kappa_4|)+O(|\epsilon|^3)$ from \Cref{lem:joint-critical-expansion} provides a natural scale for $\tau$. For $T=\tau/(s_{\mathrm{loc}}-s_c)\to T_0\in[0,\infty]$,
\begin{equation}
 w\longrightarrow F\!\left(\frac{|\kappa_4|}{\mu_4}T_0\right).
 \label{eq:joint-general-mass}
\end{equation}
For uniform sources, $V=A^2/3$ and $\mu_4=A^4/5$ give $z_\beta-m=u(\epsilon,0)=5A^2\epsilon/(9m)+O(\epsilon^2)$ and $s_{\mathrm{loc}}-s_c\sim5\epsilon^2/(18m^2)$. Since $|\kappa_4|/\mu_4=2/3$, the limiting curve $F(2T_0/3)$ is the same on every positive interval (Fig.~\ref{fig:crossover-main}).
\fi

To relate $w$ to the rate, consider the distortion saving in \eqref{eq:endpoint-saving}. For fixed $\epsilon\ne0$, \eqref{eq:joint-mass} and $F'(0)=1/4$ give $w'(s_c+)=b(\epsilon,0)/h_\epsilon^2$, where $h_\epsilon=u(\epsilon,0)$. Since $d_\beta(m+h_\epsilon,m)\sim h_\epsilon^2/2$ as $\epsilon\to0$, its product with $w'(s_c+)$ tends to $b_*/2$.

\begin{corollary}\label{cor:joint-rate}
Under \Cref{ass:symmetric-subgaussian}, uniformly near $\beta=2$,
\[
 R(D_{\max}-\Delta)=s_c(\beta)\Delta+\frac{\Delta^2}{2K_\beta}+O(\Delta^3),\quad \Delta\downarrow0.
\]
The coefficient $K_\beta$ is positive and real analytic, with $K_2=b_*/2$ and $K_\beta=w'(s_c+)d_\beta(m+h_\epsilon,m)$ for $\beta\ne2$.
\ifextended
For fixed $\delta>0$ and $\Delta=m^\epsilon\epsilon^2\delta$, as $\epsilon\to0$ through nonzero values, the unordered pair $\{h_-/\epsilon,h_+/\epsilon\}$ converges to the roots of $x^2-d_*x-2\delta=0$ and
\begin{equation}
 R(D_{\max}-\Delta)-s_c(\beta)\Delta
 =\frac{\mu_4\delta^2}{3V^4}\epsilon^4+o(\epsilon^4).
 \label{eq:joint-rate}
\end{equation}
\fi
\end{corollary}
\begin{proof}[\ProofSketch{app:prescribed-proof}{E}]
The same moment recursion gives $\Delta=\E d_\beta(Y,m)=vC(u,v,\epsilon)$ with $C$ analytic and $C(0,0,0)=1/2$. Hence $\Delta=K_\beta\tau+O(\tau^2)$ with $K_\beta=b(\epsilon,0)C(h_\epsilon,0,\epsilon)$. For $\epsilon\ne0$, $C(h_\epsilon,0,\epsilon)=d_\beta(m+h_\epsilon,m)/h_\epsilon^2$, so $K_\beta$ extends the product $\alpha_\beta\gamma_\beta$ in \eqref{eq:endpoint-separated} for uniform sources. Since $K_2>0$, analytic inversion gives $\tau=\Delta/K_\beta+O(\Delta^2)$ uniformly. Integrating $s_c+\tau$ in $\Delta$ proves the expansion.
\ifextended
For the prescribed $\Delta$, $\tau\sim\epsilon^2\delta/K_2$ gives $u/\epsilon\to d_*$ and $v/\epsilon^2\to2\delta$, yielding the limiting roots. Substitution gives \eqref{eq:joint-rate} since $1/(2K_2)=\mu_4/(3V^4)$.
\fi
\end{proof}

\section{Discussion and Future Work}\label{sec:discussion}\label{sec:conclusion}

For a uniform source on a positive interval, the first transition is a symmetric split at $\beta=2$ and mass growing otherwise. Near $\beta=2$, the limiting probabilities depend on the path to zero rate, while the low-rate coefficients vary analytically with $\beta$. For vector sources, a natural problem is to determine which of several simultaneous contacts acquire mass and how the motion of existing points affects later transitions.

\clearpage
\nobalance
\section*{Acknowledgments}
The authors thank Google for computational access provided through the Google Antigravity Researcher Program.
In accordance with IEEE policy on the use of artificial intelligence, ChatGPT-6 Astra was used to assist in analyzing the first-transition reconstruction behavior for the special cases of a uniform source under squared-error and Itakura--Saito distortions in Sections~\ref{sec:introduction} and~\ref{sec:beta-family}, whereas the general theory for Bregman losses in Section~\ref{sec:threshold} and the analysis across the $\beta$-divergence family in Sections~\ref{sec:beta-family}--\ref{sec:joint-limit} were developed by the authors. Additionally,
Gemini 4 Carbon and ChatGPT-6.3 Astra were used to refine the exposition in this paper.
The authors take full responsibility for the problem formulation, the overall proof strategy, and the accuracy of all results.

\bibliographystyle{IEEEtran}
\bibliography{references}

@article{shannon1959coding,
  author  = {Claude E. Shannon},
  title   = {Coding theorems for a discrete source with a fidelity criterion},
  journal = {IRE Int. Conv. Rec.},
  volume  = {7},
  number  = {4},
  pages   = {142--163},
  year    = {1959}
}

@book{cover2006elements,
  author    = {Thomas M. Cover and Joy A. Thomas},
  title     = {Elements of Information Theory},
  edition   = {2nd},
  publisher = {Wiley},
  address   = {Hoboken, NJ, USA},
  year      = {2006}
}

@article{bregman1967relaxation,
  author  = {L. M. Bregman},
  title   = {The relaxation method of finding the common point of convex sets and its application to the solution of problems in convex programming},
  journal = {USSR Comput. Math. Math. Phys.},
  volume  = {7},
  number  = {3},
  pages   = {200--217},
  year    = {1967}
}

@article{csiszar1974extremum,
  author  = {Imre Csisz{\'a}r},
  title   = {On an extremum problem of information theory},
  journal = {Studia Sci. Math. Hungar.},
  volume  = {9},
  pages   = {57--71},
  year    = {1974}
}

@article{gneiting2011forecasts,
  author  = {Tilmann Gneiting},
  title   = {Making and evaluating point forecasts},
  journal = {J. Amer. Statist. Assoc.},
  volume  = {106},
  number  = {494},
  pages   = {746--762},
  year    = {2011}
}

@article{banerjee2005predictor,
  author  = {Arindam Banerjee and Xin Guo and Hui Wang},
  title   = {On the optimality of conditional expectation as a {Bregman} predictor},
  journal = {IEEE Trans. Inf. Theory},
  volume  = {51},
  number  = {7},
  pages   = {2664--2669},
  year    = {2005}
}

@article{banerjee2005clustering,
  author  = {Arindam Banerjee and Srujana Merugu and Inderjit S. Dhillon and Joydeep Ghosh},
  title   = {Clustering with {Bregman} divergences},
  journal = {J. Mach. Learn. Res.},
  volume  = {6},
  pages   = {1705--1749},
  year    = {2005}
}

@phdthesis{fix_1977_rate_distortion,
  author  = {Stephen Lynn Fix},
  title   = {Rate Distortion Functions for Continuous Alphabet Memoryless Sources},
  school  = {Univ. Michigan},
  address = {Ann Arbor, MI, USA},
  year    = {1977}
}

@inproceedings{fix1978squared,
  author    = {Stephen L. Fix},
  title     = {Rate distortion functions for squared error distortion measures},
  booktitle = {Proc. 16th Annu. Allerton Conf. Commun., Control, Comput.},
  pages     = {704--711},
  year      = {1978}
}

@article{rose_1994_mapping,
  author  = {Kenneth Rose},
  title   = {A mapping approach to rate-distortion computation and analysis},
  journal = {IEEE Trans. Inf. Theory},
  volume  = {40},
  number  = {6},
  pages   = {1939--1952},
  year    = {1994}
}

@article{rose1998deterministic,
  author  = {Kenneth Rose},
  title   = {Deterministic annealing for clustering, compression, classification, regression, and related optimization problems},
  journal = {Proc. IEEE},
  volume  = {86},
  number  = {11},
  pages   = {2210--2239},
  year    = {1998}
}

@article{mavridis2023annealing,
  author  = {Christos N. Mavridis and John S. Baras},
  title   = {Online deterministic annealing for classification and clustering},
  journal = {IEEE Trans. Neural Netw. Learn. Syst.},
  volume  = {34},
  number  = {10},
  pages   = {7125--7134},
  year    = {2023}
}

@article{blahut1972computation,
  author  = {Richard E. Blahut},
  title   = {Computation of channel capacity and rate-distortion functions},
  journal = {IEEE Trans. Inf. Theory},
  volume  = {18},
  number  = {4},
  pages   = {460--473},
  year    = {1972}
}

@article{csiszar1974computation,
  author  = {Imre Csisz{\'a}r},
  title   = {On the computation of rate-distortion functions},
  journal = {IEEE Trans. Inf. Theory},
  volume  = {20},
  number  = {1},
  pages   = {122--124},
  year    = {1974}
}

@article{cyranski1981general,
  author  = {John F. Cyranski},
  title   = {Necessary and sufficient conditions to solve the rate distortion problem for general alphabets},
  journal = {Inf. Sci.},
  volume  = {24},
  number  = {3},
  pages   = {217--227},
  year    = {1981}
}

@inproceedings{agmon2021critical,
  author    = {Shlomi Agmon and Etam Benger and Or Ordentlich and Naftali Tishby},
  title     = {Critical slowing down near topological transitions in rate-distortion problems},
  booktitle = {Proc. IEEE Int. Symp. Inf. Theory (ISIT)},
  pages     = {2625--2630},
  year      = {2021}
}

@article{agmon2024root,
  author  = {Shlomi Agmon},
  title   = {Root tracking for rate-distortion: Approximating a solution curve with higher implicit multivariate derivatives},
  journal = {IEEE Trans. Inf. Theory},
  volume  = {70},
  number  = {3},
  pages   = {1540--1587},
  year    = {2024}
}

@misc{zou_fan_gao_wang_2026_noncompact,
  author       = {Jiayang Zou and Luyao Fan and Jiayang Gao and Jia Wang},
  title        = {Rate-distortion theory with lower semi-continuous distortion on noncompact alphabets},
  howpublished = {arXiv:2601.07246v3},
  year         = {2026}
}

@article{csiszar1975geometry,
  author  = {Imre Csisz{\'a}r},
  title   = {{$I$}-divergence geometry of probability distributions and minimization problems},
  journal = {Ann. Probab.},
  volume  = {3},
  number  = {1},
  pages   = {146--158},
  year    = {1975}
}

@article{csiszar2003projections,
  author  = {Imre Csisz{\'a}r and Franti{\v{s}}ek Mat{\'u}{\v{s}}},
  title   = {Information projections revisited},
  journal = {IEEE Trans. Inf. Theory},
  volume  = {49},
  number  = {6},
  pages   = {1474--1490},
  year    = {2003}
}

@article{hoeffding1963probability,
  author  = {Wassily Hoeffding},
  title   = {Probability inequalities for sums of bounded random variables},
  journal = {J. Amer. Statist. Assoc.},
  volume  = {58},
  number  = {301},
  pages   = {13--30},
  year    = {1963}
}

@article{hennequin2011beta,
  author  = {Romain Hennequin and Bertrand David and Roland Badeau},
  title   = {Beta-divergence as a subclass of {Bregman} divergence},
  journal = {IEEE Signal Process. Lett.},
  volume  = {18},
  number  = {2},
  pages   = {83--86},
  year    = {2011}
}

@article{fevotte2011algorithms,
  author  = {C{\'e}dric F{\'e}votte and J{\'e}r{\^o}me Idier},
  title   = {Algorithms for nonnegative matrix factorization with the {$\beta$}-divergence},
  journal = {Neural Comput.},
  volume  = {23},
  number  = {9},
  pages   = {2421--2456},
  year    = {2011}
}

@article{gray1980distortion,
  author  = {Robert M. Gray and Andres Buzo and Gray, Jr., Augustine H. and Yasuo Matsuyama},
  title   = {Distortion measures for speech processing},
  journal = {IEEE Trans. Acoust., Speech, Signal Process.},
  volume  = {28},
  number  = {4},
  pages   = {367--376},
  year    = {1980}
}

@article{buzo1986quotient,
  author  = {Andr{\'e}s Buzo and Federico Kuhlmann and Carlos Rivera},
  title   = {Rate-distortion bounds for quotient-based distortions with application to {Itakura--Saito} distortion measures},
  journal = {IEEE Trans. Inf. Theory},
  volume  = {32},
  number  = {2},
  pages   = {141--147},
  year    = {1986}
}

@inproceedings{watanabe_2020_discrete_is,
  author    = {Kazuho Watanabe},
  title     = {Discrete optimal reconstruction distributions for {Itakura--Saito} distortion measure},
  booktitle = {Proc. IEEE Int. Symp. Inf. Theory (ISIT)},
  pages     = {2399--2404},
  year      = {2020}
}

@techreport{watanabe2024report,
  author      = {Kazuho Watanabe},
  title       = {Information theoretic interpretation and design of generalized {Bayesian} learning methods},
  institution = {Toyohashi University of Technology},
  type        = {{JSPS KAKENHI} Final Research Report},
  number      = {19K11825},
  month       = jun,
  year        = {2024},
  note        = {in Japanese},
  url         = {https://kaken.nii.ac.jp/file/KAKENHI-PROJECT-19K11825/19K11825seika.pdf}
}

@article{marchal2017subgaussianity,
  author  = {Olivier Marchal and Julyan Arbel},
  title   = {On the sub-{Gaussianity} of the beta and {Dirichlet} distributions},
  journal = {Electron. Commun. Probab.},
  volume  = {22},
  number  = {54},
  pages   = {1--14},
  year    = {2017}
}

@article{arbel2020strict,
  author  = {Julyan Arbel and Olivier Marchal and Hien D. Nguyen},
  title   = {On strict sub-{Gaussianity}, optimal proxy variance and symmetry for bounded random variables},
  journal = {ESAIM Probab. Stat.},
  volume  = {24},
  pages   = {39--55},
  year    = {2020}
}

@misc{zou_phase_transition_extended,
  author       = {Jiayang Zou and Tiancheng Shan and Luyao Fan and Jiayang Gao and Jia Wang},
  title        = {The first phase transition in rate-distortion theory with {Bregman} losses: Support bifurcation near zero rate},
  howpublished = {{\ExtendedVersionInfo}}
}

\ifextended
\clearpage
\onecolumn
\appendices
\crefalias{section}{appendix}
\section{Variational Identities for Output Laws and Posterior Means}\label{app:prelim-proofs}

In the minimization of \eqref{eq:lagrangian}, the output law determines the normalizing factor of the Gibbs channel. Varying the output law then gives a test for optimality at each candidate reconstruction value. We first derive the test and use it to bound the number of support points. We then evaluate the least information cost of a prescribed posterior mean, which will allow us to apply the test at zero rate.

\subsection{Optimal Channels and the Contact Condition}\label{app:gibbs-channel}

\begin{proof}[Proof of \Cref{lem:output-contact}]
Let $P_Y$ be the output law of a channel $W$ and let $Q$ be any probability law on $S$. The chain rule for relative entropy gives
\[
 \E_X\KL(W(\cdot\mid X)\|Q)=I(X;Y)+\KL(P_Y\|Q).
\]
Thus minimizing the left-hand side over $Q$ recovers $I(X;Y)$ at $Q=P_Y$. After adding the distortion penalty, we can minimize over $W$ first. Indeed, the definition of $W_Q$ in \Cref{lem:output-contact} gives
\begin{align*}
 &\E_X\KL(W(\cdot\mid X)\|Q)+s\,\E d_\phi(X,Y)\\
 &\qquad=J_s(Q)+\E_X\KL\bigl(W(\cdot\mid X)\big\|W_Q(\cdot\mid X)\bigr).
\end{align*}
The identity also holds when the divergences are infinite, since the log-density of $W_Q(\cdot\mid x)$ relative to $Q$ is bounded uniformly in $x$. For fixed $Q$, the minimum is $J_s(Q)$ and requires $W=W_Q$ for $\mu$-almost every $x$.

It follows that $L(s)=\inf_Q J_s(Q)$. For each $x$, weak convergence of the output laws implies convergence of their normalizing factors by continuity of the kernel in \eqref{eq:output}. All these factors lie between the positive minimum of the kernel on $S^2$ and one. Dominated convergence therefore gives weak continuity of $J_s$, and compactness of the space of probability laws on $S$ gives attainment. The two minimizations also identify all optimal pairs. Any optimal $W$ paired with its own output law minimizes the joint objective. Conversely, if $Q$ minimizes $J_s$, the pair $(W_Q,Q)$ attains $L(s)$, so the chain rule forces the output law of $W_Q$ to be $Q$.

To decide which laws minimize $J_s$, let $P$ be any probability law on $S$. The normalizing factor is affine in $Q$, so convexity of $-\log$ gives convexity of $J_s$. The uniform lower bound on the normalizing factor permits differentiation under the expectation, giving
\[
 \left.\frac{\dd}{\dd\theta}J_s((1-\theta)Q+\theta P)\right|_{\theta=0+}
 =1-\E\!\left[\frac{Z_{s,P}(X)}{Z_{s,Q}(X)}\right]
 =1-\int_S c_{s,Q}(y)\,P(\dd y).
\]
Optimality is equivalent to nonnegativity of this derivative in every direction. Taking $P=\delta_y$ gives \eqref{eq:kkt}, which in turn ensures nonnegativity for every $P$. Finally, taking $P=Q$ yields $\int_S c_{s,Q}\,\dd Q=1$. Under \eqref{eq:kkt}, continuity of $c_{s,Q}$ then forces equality on $\supp Q$.
\end{proof}

\subsection{Finiteness of the Contact Set for Analytic Generators}\label{app:finite-support}

\begin{proof}[Proof of \Cref{prop:finite-support}]
An infinite set of contacts in the compact interval $S$ would have an accumulation point, possibly at an endpoint. We show that $c_{s,Q}$ is analytic across both endpoints and has a nonzero derivative at $b$. Together these facts rule out any such accumulation.

Expanding the Bregman loss in \eqref{eq:contact} yields
\[
 c_{s,Q}(y)
 =e^{s[\phi(y)-y\phi'(y)]}
   \E\!\left[\frac{e^{-s\phi(X)}}{Z_{s,Q}(X)}e^{s\phi'(y)X}\right].
\]
The weight $e^{-s\phi(X)}/Z_{s,Q}(X)$ is bounded on $S$. For $|t|\le T$, the sum of the absolute values in the power series for $e^{tX}$ is at most $e^{T\max\{|a|,|b|\}}$. Termwise integration against the weighted source law therefore gives a power series in $t$ of infinite radius. Substituting $t=s\phi'(y)$ shows that $c_{s,Q}$ is real analytic on an open interval containing $S$.

By the identity theorem, an accumulation of contacts in $S$ would give $c_{s,Q}\equiv1$ throughout the open interval. On the other hand, the kernel has a continuous derivative in $y$ on $S^2$, so differentiation in \eqref{eq:contact} gives
\[
 c_{s,Q}'(b)=s\phi''(b)\,\E\!\left[(X-b)
              \frac{e^{-s d_\phi(X,b)}}{Z_{s,Q}(X)}\right]<0.
\]
The strict inequality follows from $\phi''(b)>0$, $X\le b$ almost surely and $\Pr\{X<b\}>0$. Hence there are only finitely many contacts, and \Cref{lem:output-contact} gives the same conclusion for $\supp Q$.
\end{proof}

The conclusion also holds at any prescribed distortion $0<D<D_{\max}$. Indeed, attainment in \eqref{eq:rd} and the definition of $D_{\max}$ imply $R(D)>0$. Since $R$ is convex and finite on $(0,\infty)$, it has a supporting line of some slope $-s$ at $D$. Evaluating the line at $D_{\max}$ gives $s\ge R(D)/(D_{\max}-D)>0$. Any channel of distortion $D'$ has Lagrangian cost at least $R(D')+sD'\ge R(D)+sD$. A minimizer of \eqref{eq:rd} at $D$ attains this bound because its distortion is at most $D$. Thus every such minimizer has a finitely supported output law. The argument applies to all $\beta$-divergences on compact subintervals of $(0,\infty)$ and to half squared error on any compact interval in $\R$.

\subsection{Minimum Relative Entropy at a Prescribed Mean}\label{app:posterior-cost}

The contact test compares different reconstruction values. To express the comparison in terms of information and distortion, we need the least relative entropy of a posterior law with a given mean. The following minimization depends only on the source law.

\begin{proof}[Proof of \Cref{lem:posterior-cost}]
For a law $\nu$ on $S$ with mean $u$, the log-density $tx-\Lambda(t)$ of $\mu^{(t)}$ relative to $\mu$ gives the identity~\cite{csiszar1975geometry,csiszar2003projections}
\[
 \KL(\nu\|\mu)=\KL(\nu\|\mu^{(t)})+tu-\Lambda(t).
\]
Thus $\KL(\nu\|\mu)\ge\Lambda^*(u)$, with equality if a tilt has mean $u$. To find the tilt, differentiate under the expectation, which is justified by boundedness of $X$. We obtain
\[
 \Lambda'(t)=\frac{\E[Xe^{tX}]}{\E e^{tX}}=\E_{\mu^{(t)}}X,\qquad
 \Lambda''(t)=\Var_{\mu^{(t)}}(X)>0,
\]
where strict positivity follows from equivalence of the tilt and the nondegenerate law $\mu$.

For $a<u<b$, choose $v\in(u,b)$. By the definition of $b$, $\mu([v,b])>0$, so for $t>0$,
\[
 tu-\Lambda(t)\le t(u-v)-\log\mu([v,b])\longrightarrow-\infty
 \quad(t\to+\infty).
\]
Choosing $v\in(a,u)$ and using $\mu([a,v])>0$ gives the same limit as $t\to-\infty$. Strict concavity now yields a unique maximizer $t$ satisfying $\Lambda'(t)=u$. The identity above makes $\mu^{(t)}$ the unique minimizing law. In particular, $t\mapsto\Lambda'(t)$ maps $\R$ bijectively onto $(a,b)$. Differentiating $\Lambda^*(u)=tu-\Lambda(t)$ along its inverse gives
\[
 (\Lambda^*)'(u)=t,\qquad
 (\Lambda^*)''(u)=\frac{1}{\Lambda''(t)},\qquad u=\Lambda'(t).
\]

At an endpoint $e$, the only feasible law is $\delta_e$, with relative entropy $-\log\mu(\{e\})$. For $e=b$, the function $tb-\Lambda(t)=-\log\E e^{t(X-b)}$ increases to $-\log\mu(\{b\})$ as $t\to+\infty$ by bounded convergence. For $e=a$, let $t\to-\infty$ in the same argument. Both formulas include the value $+\infty$ when $\mu(\{e\})=0$.
\end{proof}

\section{The Global Threshold for a Constant Reconstruction}\label{app:general-proofs}

A candidate reconstruction value $y$ and a posterior mean $u$ play different roles in the contact test. Relative to the constant $m$, reporting $u$ saves $B(u)=d_\phi(u,m)$ in conditional expected loss. Reporting $y$ instead reduces this saving by $d_\phi(u,y)$. Optimizing over both variables gives the first critical multiplier.

\subsection{From the Contact Inequality to the Zero-Rate Slope}\label{app:critical-multiplier}

\begin{proof}[Proof of \Cref{thm:bregman-criterion}]
For $Q=\delta_m$, \eqref{eq:contact} gives $c_s(y)=\E\exp\{s[B(X)-d_\phi(X,y)]\}$. The loss difference is affine in $X$, since
\[
 s[B(x)-d_\phi(x,y)]=sB(y)+t_y(x-y),\qquad
 t_y=s[\phi'(y)-\phi'(m)].
\]
Consequently, $\log c_s(y)=sB(y)+\Lambda(t_y)-t_y y$. By \eqref{eq:posterior-cost}, $t_y u-\Lambda^*(u)\le\Lambda(t_y)$ for all $u\in S$, with equality at $u=\Lambda'(t_y)$. Substituting the maximum over $u$ for $\Lambda(t_y)$ and using the affine identity at $x=u$ gives
\[
 \log c_s(y)=\max_{u\in S}\{sB(u)-\Lambda^*(u)-s d_\phi(u,y)\}.
\]
For fixed $u$ the maximum over $y$ is attained only at $y=u$. Hence $c_s\le1$ throughout $S$ if and only if $\Lambda^*(u)\ge sB(u)$ for every $u\in S$. Under this inequality, the expression in braces vanishes precisely when $u=y$ and $\Lambda^*(y)=sB(y)$. This identifies all contacts whenever $\delta_m$ is optimal.

Since $\Lambda^*(m)=B(m)=0$ and $B(u)>0$ for $u\ne m$, \Cref{lem:output-contact} gives the infimum in \eqref{eq:global-threshold}. To evaluate the ratio near $m$, recall from Appendix~\ref{app:posterior-cost} that $(\Lambda^*)'(m)=0$ and $(\Lambda^*)''(m)=1/V$. Taylor expansion gives
\[
 \Lambda^*(m+h)=\frac{h^2}{2V}+O(h^3),\qquad
 B(m+h)=\frac{\phi''(m)}{2}h^2+O(h^3).
\]
Thus the ratio tends to $s_{\mathrm{loc}}$, giving $s_c\le s_{\mathrm{loc}}$. It is positive away from $m$, since for $u\ne m$ the function $t\mapsto tu-\Lambda(t)$ vanishes at zero and has nonzero derivative there. Moreover, $\Lambda^*$ is lower semicontinuous as a supremum of affine functions. Extending the ratio by $s_{\mathrm{loc}}$ at $m$ therefore gives a positive lower semicontinuous function on the compact interval $S$, so $s_c>0$. A quantitative bound follows from Hoeffding's lemma~\cite{hoeffding1963probability}. Maximizing $t(u-m)-t^2(b-a)^2/8$ gives $\Lambda^*(u)\ge2(u-m)^2/(b-a)^2$, while $B(u)\le(u-m)^2\max_S\phi''/2$. Hence $s_c\ge4/[(b-a)^2\max_S\phi'']$.

It remains to relate the critical multiplier to $R$. Minimizing $I(X;Y)+sD$ jointly over channels and upper bounds $D\ge\E d_\phi(X,Y)$ gives $L(s)=\inf_{D\ge0}\{R(D)+sD\}$. At $D_{\max}$ the expression equals $sD_{\max}$, the cost of the constant reconstruction, and at larger distortions it exceeds that cost. Thus $Y=m$ is optimal precisely when
\[
 s\le\frac{R(D)}{D_{\max}-D}\qquad(0\le D<D_{\max}).
\]
By convexity of $R$ and $R(D_{\max})=0$, the ratios on the right decrease to the negative of the left derivative as $D\uparrow D_{\max}$. Their infimum therefore gives $s_c=-R'_-(D_{\max})$.
\end{proof}

For half squared error, the bound $\Lambda^*(u)\ge s(u-m)^2/2$ extends from $S$ to $\R$ because $\Lambda^*(u)=+\infty$ off $S$. Taking convex conjugates gives $\Lambda(t)-mt\le t^2/(2s)$ for every $t$. Conjugating again recovers the first inequality, so $1/s_c$ is the least admissible proxy variance.

For $X\sim\Unif[1,3]$ under Itakura--Saito distortion, the limiting ratio at $m=2$ is $s_{\mathrm{loc}}=12$, yet the global minimum is approximately $10.84110$ at $u\simeq1.47712$ (\Cref{tab:first-locations}). To see how a second contact can occur before the mean loses local stability, differentiate \eqref{eq:contact} for $Q=\delta_m$. Since $\partial_y d_\phi(x,y)=\phi''(y)(y-x)$ and $\E(X-m)=0$, we obtain
\[
 c_s'(m)=0,\qquad
 c_s''(m)=-s\phi''(m)+s^2\phi''(m)^2 V.
\]
For $s<s_{\mathrm{loc}}$ the second derivative is negative. To test whether a second contact occurs in this range, we compare the cubic terms of the information cost and the weighted saving.

\subsection{A Cubic Test for Contact Away from the Mean}\label{app:separated-contact}

\begin{proof}[Proof of \Cref{prop:bregman-separated}]
Since $\Lambda''(0)=V$ and $\Lambda'''(0)=\kappa_3$, the tilt parameter $t_h$ for mean $m+h$ solves
\[
 h=Vt_h+\frac{\kappa_3}{2}t_h^2+O(t_h^3).
\]
The inverse function theorem first gives $t_h=h/V+O(h^2)$. Substituting this estimate in the quadratic term gives $t_h=h/V-\kappa_3 h^2/(2V^3)+O(h^3)$. Integrating $(\Lambda^*)'(m+h)=t_h$ from zero and expanding the generator about $m$ yield
\begin{align*}
 \Lambda^*(m+h)&=\frac{h^2}{2V}
       \left(1-\frac{\kappa_3 h}{3V^2}+O(h^2)\right),\\
 s_{\mathrm{loc}}B(m+h)&=\frac{h^2}{2V}
       \left(1+\frac{\phi'''(m)h}{3\phi''(m)}+O(h^2)\right).
\end{align*}
Dividing gives \eqref{app:br-eq-local-expansion}. Since $m$ is interior to $S$, we can choose $h$ of either sign. If the sum in parentheses in \eqref{app:br-eq-local-expansion} is nonzero, choosing a small $h$ of the same sign makes the ratio strictly less than one. The extended ratio of Appendix~\ref{app:critical-multiplier} then attains its minimum $s_c<s_{\mathrm{loc}}$ at some $z\ne m$, which is a contact by \Cref{thm:bregman-criterion}. For half squared error, the test recovers the necessary condition $\kappa_3=0$ for strict sub-Gaussianity~\cite[Prop.~3.2]{arbel2020strict}.

To determine whether the new contact carries mass at $s_c$, consider any optimal pair $(X,Y)$ at $s_c$. By optimality of $\delta_m$ and \eqref{eq:endpoint-saving},
\[
 s_c\E B(Y)=s_c(D_{\max}-\E d_\phi(X,Y))=I(X;Y).
\]
For almost every $y$ under the output law, $P_{X\mid Y=y}$ has mean $y$. Applying \Cref{lem:posterior-cost} to these posterior laws gives
\[
 I(X;Y)=\E_Y\KL(P_{X\mid Y}\|\mu)
   \ge \E\Lambda^*(Y)\ge s_c\E B(Y).
\]
Thus $\Lambda^*(Y)=s_c B(Y)$ almost surely. In particular, every optimal law is supported on the contacts of $\delta_m$. If the only contacts are $m$ and $z$, the identity $\E Y=m$ gives $\Pr\{Y=z\}(z-m)=0$, proving uniqueness.
\end{proof}

\section{The Optimal Two-Symbol Law for a Uniform Source}\label{app:br-global}

The proof of \Cref{thm:beta-family} begins with the optimal law at $s_c$. Its contacts determine where the support can lie just above $s_c$, even when one of the probabilities tends to zero. We first locate the contacts and determine the signs of the relevant derivatives. We then use these signs to count the support points and, in the nonquadratic case, to differentiate the probability of the entering point.

\subsection{Location and Order of Contact at the Threshold}
\label{app:uniform-tilt}\label{app:br-unique}\label{app:br-quadratic}

Let $X\sim\Unif[m-A,m+A]$ with $A>0$. For half squared error we allow any $m\in\R$. For $\beta\ne2$ we assume $m>A$ and write $\epsilon=\beta-2$ and $\sigma=\sign(\epsilon)$. Symmetry of $X-m$ makes $\Lambda(t)-mt$ even. Substituting $-t$ for $t$ in \eqref{eq:posterior-cost} therefore gives
\[
 J(r):=\Lambda^*(m+r)=\Lambda^*(m-r),\qquad 0\le r<A.
\]
By \Cref{lem:posterior-cost}, the least relative entropy of a posterior with mean $m+r$ is the same as for mean $m-r$. The corresponding savings $B(m\pm r)=d_\beta(m\pm r,m)$ can differ. For $\beta\ne2$, we will show that the larger saving is
\[
 B_\sigma(r):=B(m+\sigma r)=d_\beta(m+\sigma r,m),\qquad 0<r<A.
\]
We set $B_\sigma(0)=0$. Thus the search for a contact away from $m$ reduces to minimizing the ratio $J/B_\sigma$.

\begin{lemma}[Critical contacts for a uniform source]\label{lem:critical-uniform-contacts}
At $s_c$ the unique optimal law is $\delta_m$. For $\beta=2$, $s_c=3/A^2$, the sole contact is $m$, and $c_{s_c}^{(4)}(m)<0$. For $\beta\ne2$, the only contacts are $m$ and $z_\beta=m+\sigma r_*$, where $r_*$ is the unique stationary point of $J/B_\sigma$ in $(0,A)$. The ratio has strictly positive second derivative at $r_*$, and $c_{s_c}''(m)$ and $c_{s_c}''(z_\beta)$ are both negative.
\end{lemma}

In Fig.~\ref{fig:appendix-critical-contacts} the output law is held fixed at $\delta_m$ as $s$ increases. The dashed curves show where the contact inequality first fails, near $m=2$ for $\beta=2$ and near $z_0\simeq1.47712$ for $\beta=0$.

\begin{figure}[htbp]
 \centering
 \begin{tikzpicture}[font=\footnotesize,
  critical/.style={blue!48!black,line width=1.05pt,line join=round},
  above/.style={black!75,line width=.85pt,dash pattern=on 3.4pt off 2pt,line join=round}]
  \begin{scope}[x=6.15cm,y=.14cm]
    \begin{scope}[shift={(-1.6,0)}]
      \node[anchor=west] at (1.6,8.5) {(a) Half squared error};
      \draw[black!60] (1.6,5.9)--(1.6,-12)--(2.4,-12);
      \draw[black!38] (1.6,0)--(2.4,0);
      \foreach \val in {-10,-5,0,5}{
        \draw[black!60] (1.6,\val)--++(-2pt,0)
          node[left=1pt,text=black] {\(\val\)};
      }
      \foreach \val/\lbl in {1.6/1.6,1.8/1.8,2/{m=2},2.2/2.2,2.4/2.4}{
        \draw[black!60] (\val,-12)--++(0,-2pt)
          node[below=1pt,text=black] {\(\lbl\)};
      }
      \draw[critical] plot coordinates {
        (1.6,-10.56869) (1.61,-9.58935) (1.62,-8.67719) (1.63,-7.82943) (1.64,-7.04329)
        (1.65,-6.31602) (1.66,-5.64488) (1.67,-5.02718) (1.68,-4.46025) (1.69,-3.94147)
        (1.7,-3.46823) (1.71,-3.03799) (1.72,-2.64824) (1.73,-2.29652) (1.74,-1.98041)
        (1.75,-1.69757) (1.76,-1.44569) (1.77,-1.22253) (1.78,-1.02592) (1.79,-0.85375)
        (1.8,-0.70397) (1.81,-0.57463) (1.82,-0.46383) (1.83,-0.36976) (1.84,-0.29067)
        (1.85,-0.22493) (1.86,-0.17096) (1.87,-0.12730) (1.88,-0.09255) (1.89,-0.06543)
        (1.9,-0.04474) (1.91,-0.02939) (1.92,-0.01836) (1.93,-0.01077) (1.94,-0.00582)
        (1.95,-0.00281) (1.96,-0.00115) (1.97,-0.00036) (1.98,-0.00007) (1.99,-0.00000)
        (2,0.00000) (2.01,-0.00000) (2.02,-0.00007) (2.03,-0.00036) (2.04,-0.00115)
        (2.05,-0.00281) (2.06,-0.00582) (2.07,-0.01077) (2.08,-0.01836) (2.09,-0.02939)
        (2.1,-0.04474) (2.11,-0.06543) (2.12,-0.09255) (2.13,-0.12730) (2.14,-0.17096)
        (2.15,-0.22493) (2.16,-0.29067) (2.17,-0.36976) (2.18,-0.46383) (2.19,-0.57463)
        (2.2,-0.70397) (2.21,-0.85375) (2.22,-1.02592) (2.23,-1.22253) (2.24,-1.44569)
        (2.25,-1.69757) (2.26,-1.98041) (2.27,-2.29652) (2.28,-2.64824) (2.29,-3.03799)
        (2.3,-3.46823) (2.31,-3.94147) (2.32,-4.46025) (2.33,-5.02718) (2.34,-5.64488)
        (2.35,-6.31602) (2.36,-7.04329) (2.37,-7.82943) (2.38,-8.67719) (2.39,-9.58935)
        (2.4,-10.56869)
      };
      \draw[above] plot coordinates {
        (1.6,-0.14021) (1.61,0.41402) (1.62,0.90385) (1.63,1.33257) (1.64,1.70342)
        (1.65,2.01965) (1.66,2.28445) (1.67,2.50101) (1.68,2.67247) (1.69,2.80194)
        (1.7,2.89249) (1.71,2.94716) (1.72,2.96891) (1.73,2.96067) (1.74,2.92531)
        (1.75,2.86565) (1.76,2.78441) (1.77,2.68429) (1.78,2.56789) (1.79,2.43772)
        (1.8,2.29625) (1.81,2.14584) (1.82,1.98875) (1.83,1.82718) (1.84,1.66321)
        (1.85,1.49883) (1.86,1.33593) (1.87,1.17630) (1.88,1.02160) (1.89,0.87340)
        (1.9,0.73314) (1.91,0.60217) (1.92,0.48169) (1.93,0.37278) (1.94,0.27643)
        (1.95,0.19346) (1.96,0.12460) (1.97,0.07043) (1.98,0.03141) (1.99,0.00787)
        (2,0.00000) (2.01,0.00787) (2.02,0.03141) (2.03,0.07043) (2.04,0.12460)
        (2.05,0.19346) (2.06,0.27643) (2.07,0.37278) (2.08,0.48169) (2.09,0.60217)
        (2.1,0.73314) (2.11,0.87340) (2.12,1.02160) (2.13,1.17630) (2.14,1.33593)
        (2.15,1.49883) (2.16,1.66321) (2.17,1.82718) (2.18,1.98875) (2.19,2.14584)
        (2.2,2.29625) (2.21,2.43772) (2.22,2.56789) (2.23,2.68429) (2.24,2.78441)
        (2.25,2.86565) (2.26,2.92531) (2.27,2.96067) (2.28,2.96891) (2.29,2.94716)
        (2.3,2.89249) (2.31,2.80194) (2.32,2.67247) (2.33,2.50101) (2.34,2.28445)
        (2.35,2.01965) (2.36,1.70342) (2.37,1.33257) (2.38,0.90385) (2.39,0.41402)
        (2.4,-0.14021)
      };
      \fill[blue!48!black] (2,0) circle (1.8pt);
    \end{scope}
  \end{scope}
  \begin{scope}[xshift=6.10cm,x=5.72cm,y=.14cm]
    \begin{scope}[shift={(-1.34,0)}]
      \node[anchor=west] at (1.34,8.5) {(b) Itakura--Saito distortion};
      \draw[black!60] (1.34,5.9)--(1.34,-12)--(2.20,-12);
      \draw[black!38] (1.34,0)--(2.20,0);
      \foreach \val in {-10,-5,0,5}{
        \draw[black!60] (1.34,\val)--++(-2pt,0)
          node[left=1pt,text=black] {\(\val\)};
      }
      \foreach \val/\lbl in {1.4/1.4,1.6/1.6,1.8/1.8,2/{m=2},2.2/2.2}{
        \draw[black!60] (\val,-12)--++(0,-2pt)
          node[below=1pt,text=black] {\(\lbl\)};
      }
      \draw[critical] plot coordinates {
        (1.34,-8.17421) (1.35,-6.76045) (1.36,-5.51913) (1.37,-4.43771) (1.38,-3.50418)
        (1.39,-2.70700) (1.4,-2.03514) (1.41,-1.47805) (1.42,-1.02563) (1.43,-0.66827)
        (1.44,-0.39679) (1.45,-0.20249) (1.46,-0.07708) (1.47,-0.01272) (1.4771175,0.00000)
        (1.48,-0.00199) (1.49,-0.03788) (1.5,-0.11381) (1.51,-0.22357) (1.52,-0.36137)
        (1.53,-0.52179) (1.54,-0.69979) (1.55,-0.89071) (1.56,-1.09023) (1.57,-1.29439)
        (1.58,-1.49957) (1.59,-1.70248) (1.6,-1.90016) (1.61,-2.08995) (1.62,-2.26949)
        (1.63,-2.43673) (1.64,-2.58988) (1.65,-2.72744) (1.66,-2.84816) (1.67,-2.95104)
        (1.68,-3.03533) (1.69,-3.10049) (1.7,-3.14620) (1.71,-3.17238) (1.72,-3.17910)
        (1.73,-3.16665) (1.74,-3.13547) (1.75,-3.08618) (1.76,-3.01955) (1.77,-2.93650)
        (1.78,-2.83807) (1.79,-2.72543) (1.8,-2.59987) (1.81,-2.46278) (1.82,-2.31564)
        (1.83,-2.16003) (1.84,-1.99759) (1.85,-1.83005) (1.86,-1.65919) (1.87,-1.48683)
        (1.88,-1.31487) (1.89,-1.14522) (1.9,-0.97982) (1.91,-0.82067) (1.92,-0.66974)
        (1.93,-0.52906) (1.94,-0.40063) (1.95,-0.28647) (1.96,-0.18861) (1.97,-0.10904)
        (1.98,-0.04977) (1.99,-0.01277) (2,0.00000) (2.01,-0.01341) (2.02,-0.05490)
        (2.03,-0.12635) (2.04,-0.22962) (2.05,-0.36652) (2.06,-0.53883) (2.07,-0.74828)
        (2.08,-0.99658) (2.09,-1.28538) (2.1,-1.61630) (2.11,-1.99090) (2.12,-2.41071)
        (2.13,-2.87720) (2.14,-3.39181) (2.15,-3.95590) (2.16,-4.57082) (2.17,-5.23785)
        (2.18,-5.95822) (2.19,-6.73312) (2.2,-7.56370)
      };
      \draw[above] plot coordinates {
        (1.34,-1.70353) (1.35,-0.45655) (1.36,0.61729) (1.37,1.53073) (1.38,2.29599)
        (1.39,2.92480) (1.4,3.42838) (1.41,3.81750) (1.42,4.10242) (1.43,4.29296)
        (1.44,4.39847) (1.45,4.42784) (1.46,4.38953) (1.47,4.29157) (1.4771175,4.18969)
        (1.48,4.14153) (1.49,3.94660) (1.5,3.71351) (1.51,3.44863) (1.52,3.15790)
        (1.53,2.84687) (1.54,2.52072) (1.55,2.18426) (1.56,1.84192) (1.57,1.49777)
        (1.58,1.15556) (1.59,0.81866) (1.6,0.49015) (1.61,0.17278) (1.62,-0.13103)
        (1.63,-0.41915) (1.64,-0.68971) (1.65,-0.94116) (1.66,-1.17219) (1.67,-1.38177)
        (1.68,-1.56909) (1.69,-1.73360) (1.7,-1.87496) (1.71,-1.99305) (1.72,-2.08796)
        (1.73,-2.15995) (1.74,-2.20949) (1.75,-2.23720) (1.76,-2.24386) (1.77,-2.23042)
        (1.78,-2.19795) (1.79,-2.14766) (1.8,-2.08087) (1.81,-1.99902) (1.82,-1.90363)
        (1.83,-1.79634) (1.84,-1.67886) (1.85,-1.55296) (1.86,-1.42048) (1.87,-1.28334)
        (1.88,-1.14348) (1.89,-1.00289) (1.9,-0.86361) (1.91,-0.72768) (1.92,-0.59718)
        (1.93,-0.47420) (1.94,-0.36084) (1.95,-0.25920) (1.96,-0.17138) (1.97,-0.09948)
        (1.98,-0.04557) (1.99,-0.01173) (2,0.00000) (2.01,-0.01240) (2.02,-0.05094)
        (2.03,-0.11757) (2.04,-0.21423) (2.05,-0.34283) (2.06,-0.50522) (2.07,-0.70323)
        (2.08,-0.93863) (2.09,-1.21317) (2.1,-1.52853) (2.11,-1.88636) (2.12,-2.28826)
        (2.13,-2.73578) (2.14,-3.23043) (2.15,-3.77365) (2.16,-4.36684) (2.17,-5.01137)
        (2.18,-5.70853) (2.19,-6.45957) (2.2,-7.26570)
      };
      \fill[blue!48!black] (2,0) circle (1.8pt);
      \draw[black!70] (1.4771175,-.65)--(1.50,-4.8)
        node[below=0pt,text=black] {\(z_0\)};
      \draw[blue!48!black,fill=white,line width=.8pt] (1.4771175,0) circle (2pt);
    \end{scope}
  \end{scope}
  \node[rotate=90] at (-.84,-.4) {\(10^3\log c_{s,\delta_m}(y)\)};
  \node at (5.5,-2.53) {Reconstruction \(y\)};
\end{tikzpicture}
 \caption{Singleton contact test for $\delta_m$ on $[1,3]$ ($m=2$). Solid curves plot $10^3\log c_{s_c,\delta_m}(y)$ at $s=s_c$; dashed curves correspond to $s=3.15$ in (a) and $s=s_c+0.10$ in (b), where positive values rule out $\delta_m$. Filled circles mark the unit mass at $m=2$, and the open circle marks the zero-mass separated contact at $z_0\approx 1.47712$.}
 \label{fig:appendix-critical-contacts}
\end{figure}
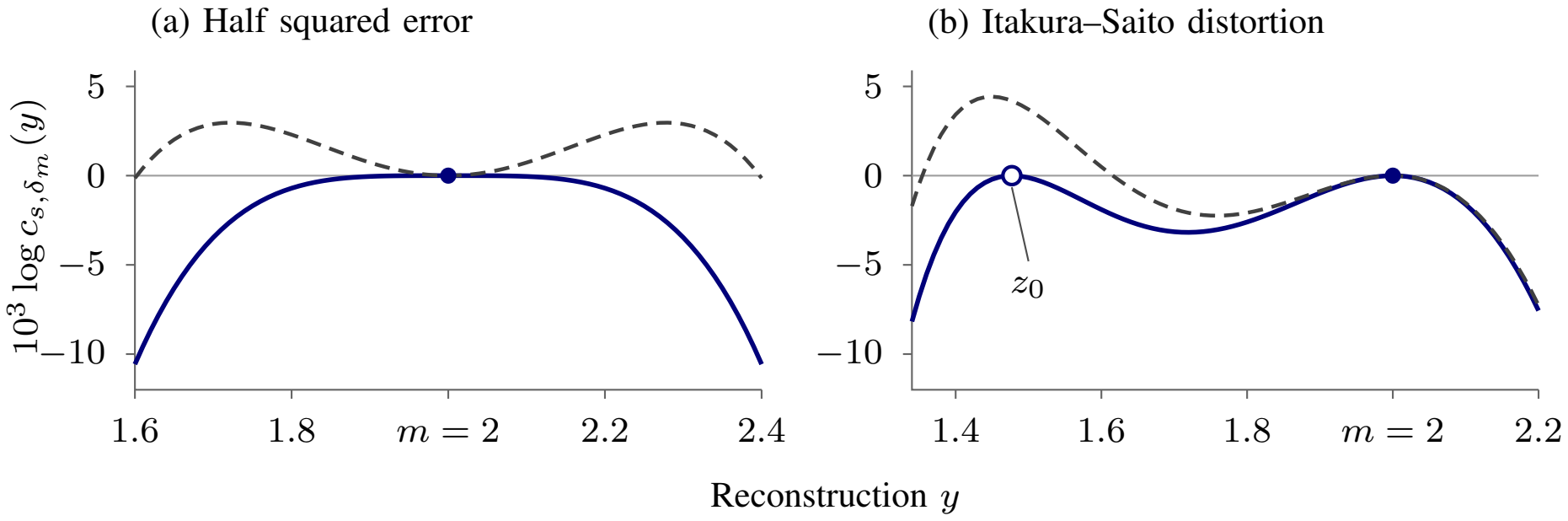

\begin{proof}[Proof of \Cref{lem:critical-uniform-contacts}]
For half squared error, writing $Z=X-m$ gives $d_2(X,m)-d_2(X,m+h)=hZ-h^2/2$. At $s_0=1/V=3/A^2$ we obtain
\[
 c_{s_0}(m+h)=e^{-s_0h^2/2}\E e^{s_0 hZ}
 =e^{-s_0h^2/2}\frac{\sinh(A s_0 h)}{A s_0 h}.
\]
In the power series for $\sinh x/x$ and $e^{x^2/6}$, the constant and quadratic coefficients agree. For $k\ge2$, $(2k+1)!>6^k k!$, as follows by multiplying the inequalities $(2j)(2j+1)\ge 6j$ for $1\le j\le k$. Hence $\sinh x/x<e^{x^2/6}$ for $x\ne0$. Since $(A s_0 h)^2/6=s_0h^2/2$, the only contact at $s_0$ is $m$. The contact criterion and $s_c\le s_{\mathrm{loc}}=s_0$ now give $s_c=s_0$. As shown at the end of Appendix~\ref{app:separated-contact}, every optimal law at $s_c$ is supported on the contacts of $\delta_m$, proving uniqueness. Symmetry eliminates the odd terms, and $s_cV=1$ cancels the quadratic term, leaving
\[
 c_{s_c}^{(4)}(m)=s_c^4(\E Z^4-3V^2)=-\frac{2}{15}s_c^4 A^4<0.
\]

For $\beta\ne2$, the uniform source has $\kappa_3=0$ and $\phi_\beta'''(m)/\phi_\beta''(m)=\epsilon/m\ne0$. Thus \Cref{prop:bregman-separated} gives $s_c<s_{\mathrm{loc}}$ and a contact away from $m$. To determine its side, use Taylor's formula with integral remainder,
\[
 d_\beta(m\pm r,m)=r^2\int_0^1(1-u)(m\pm ur)^\epsilon\,\dd u.
\]
For $0<u<1$ the larger integrand is the one with sign $\sigma$, since $x^\epsilon$ increases for $\epsilon>0$ and decreases for $\epsilon<0$. The two sides have equal information cost, so only $m+\sigma r$ can minimize the ratio in \eqref{eq:global-threshold}. Neither endpoint is a contact because $\Lambda^*(m\pm A)=+\infty$. It follows that $J/B_\sigma$ attains its minimum $s_c$ in $(0,A)$.

We next prove that every stationary point of this ratio is a strict local minimum. The key fact, proved in \Cref{lem:tilted-uniform-monotonicity} below, is that $J''/B_\sigma''$ strictly decreases to a single minimum and then strictly increases. For a stationary point $r_0$ of $J/B_\sigma$, let $k=J(r_0)/B_\sigma(r_0)$ and $H_k=J-kB_\sigma$. The information cost and the saving vanish at zero, as do their derivatives $J'(0)=(\Lambda^*)'(m)$ and $B_\sigma'(0)=\sigma[\phi_\beta'(m)-\phi_\beta'(m)]$. Consequently,
\[
 H_k(0)=H_k'(0)=0,\qquad H_k(r_0)=H_k'(r_0)=0,
\]
where the last equality follows from stationarity. Rolle's theorem gives a zero $\xi$ of $H_k'$ in $(0,r_0)$. Applied to $H_k'$ on $[0,\xi]$ and $[\xi,r_0]$, it gives two distinct zeros of $H_k''$ in $(0,r_0)$. At both zeros $J''/B_\sigma''=k$. They must lie on opposite sides of the minimum of $J''/B_\sigma''$, so $J''(r_0)/B_\sigma''(r_0)>k$. Consequently,
\[
 (J/B_\sigma)''(r_0)=\frac{H_k''(r_0)}{B_\sigma(r_0)}>0.
\]
Two strict local minima would force an interior maximum between them. Since every stationary point has positive second derivative, the minimizing $r_*$ is the only stationary point.

To identify $r_*$ by a scalar equation, write $z=m+\sigma r=z(t)$, where $z(t)=\Lambda'(t)$ is the tilted mean. By Appendix~\ref{app:posterior-cost}, $t$ with $\sigma t>0$ parametrizes this side bijectively. At the corresponding $r$,
\[
 J(r)=tz-\Lambda(t),\qquad
 J'(r)=\sigma t,\qquad B_\sigma'(r)=\sigma\int_m^z x^{\beta-2}\,\dd x.
\]
Using $B_\sigma(r)=\int_m^z(z-x)x^{\beta-2}\,\dd x$, we can write stationarity as
\begin{align*}
 J'(r)B_\sigma(r)=J(r)B_\sigma'(r)
 \quad\Longleftrightarrow\quad
 t\int_m^z x^{\beta-1}\,\dd x
 =\Lambda(t)\int_m^z x^{\beta-2}\,\dd x .
\end{align*}
Both $t$ and the last integral have sign $\sigma$ and are nonzero. Division therefore gives exactly \eqref{eq:beta-entry-root} in either direction. Uniqueness of $r_*$ proves uniqueness of $t_\beta$ on the specified half-line. A root with $\sigma t<0$ would similarly give a stationary point of $J(r)/B(m-\sigma r)$. By \eqref{app:br-shape} and the positivity of $M$ proved below, $J''$ increases strictly, whereas $B''(m-\sigma r)=(m-\sigma r)^\epsilon$ decreases strictly. Their ratio therefore cannot attain the same value twice, as Rolle's theorem would require. At $t=0$ both quotients in \eqref{eq:beta-entry-root} are undefined and their common limit is $m$. At the minimum, $z_\beta=z(t_\beta)$ and
\[
 s_c=\frac{J(r_*)}{B_\sigma(r_*)}
     =\frac{J'(r_*)}{B_\sigma'(r_*)}
     =\frac{t_\beta}{\int_m^{z_\beta}x^{\beta-2}\,\dd x}.
\]
The contacts are thus $m$ and $z_\beta$, so \Cref{prop:bregman-separated} proves uniqueness of $\delta_m$ at $s_c$.

It remains to determine the signs of the second derivatives. At $m$ the sign follows from $s_c<s_{\mathrm{loc}}$. At $z_\beta$, differentiate the expression for $\log c_s$ in Appendix~\ref{app:critical-multiplier} to get
\[
 (\log c_s)'(y)=s\phi_\beta''(y)[\Lambda'(t_y)-y],
 \qquad t_y=s[\phi_\beta'(y)-\phi_\beta'(m)].
\]
At $s=s_c$ and $y=z_\beta$, the bracket vanishes because $t_y=t_\beta$. Using $c_{s_c}(z_\beta)=1$, $\Lambda''(t_\beta)=1/J''(r_*)$ and $\phi_\beta''(z_\beta)=B_\sigma''(r_*)$ in the second derivative gives
\begin{equation}
 c_{s_c}''(z_\beta)=-s_c\phi_\beta''(z_\beta)
    \frac{J''(r_*)-s_c B_\sigma''(r_*)}{J''(r_*)}<0.
 \label{app:br-contact-curvature}
 \qedhere
\end{equation}
\end{proof}

The preceding argument reduces uniqueness of the entry location to a comparison of second derivatives. For other symmetric sources, the same proof would require control of this ratio to establish both uniqueness and $c_{s_c}^{\prime\prime}(z_\beta)<0$. Since $J''$ is the reciprocal of a tilted variance, we can make the comparison by measuring distance from an endpoint of the uniform source interval.

\begin{lemma}[A single minimum of the ratio of second derivatives]
\label{lem:tilted-uniform-monotonicity}
For $m>A$ and $\beta\ne2$, $J''/B_\sigma''$ is strictly decreasing up to a point of $(0,A)$ and strictly increasing thereafter.
\end{lemma}

\begin{proof}
By symmetry we can evaluate $J(r)$ on the upper side of $m$ for either sign of $\epsilon$. For $0<r<A$, let $t>0$ solve $\Lambda'(t)=m+r$ and write $\theta=2At$. Under $\mu^{(t)}$, the normalized distance $U=(m+A-X)/(2A)$ has density $\theta e^{-\theta u}/(1-e^{-\theta})$ on $(0,1)$. Its mean $\bar u$ and variance $\omega$ are
\[
 \bar u(\theta)=\frac{1}{\theta}-\frac{1}{e^\theta-1},\qquad
 \omega(\theta)=-\bar u'(\theta)=\frac{1}{\theta^2}-\frac{1}{2\cosh\theta-2}.
\]
Indeed, the mean follows by integration and differentiating the normalized density gives $\bar u'=-\omega$. Thus $A-r=2A\bar u(\theta)$, $\dd r/\dd\theta=2A\omega(\theta)>0$ and $J''(r)=1/[4A^2\omega(\theta)]$. Taking a logarithmic derivative yields
\begin{equation}
 (A-r)\frac{\dd}{\dd r}\log J''(r)
 =-\frac{\bar u(\theta)\omega'(\theta)}{\omega(\theta)^2}
 =:M(\theta).
 \label{app:br-shape}
\end{equation}
Since $B_\sigma''(r)=(m+\sigma r)^\epsilon$,
\[
 \frac{\dd}{\dd r}\log\frac{J''(r)}{B_\sigma''(r)}
 =\frac{1}{m+\sigma r}
  \left[\frac{m+\sigma r}{A-r}M(\theta)-|\epsilon|\right].
\]
The factor $(m+\sigma r)/(A-r)$ increases to infinity, since its derivative is $(m+\sigma A)/(A-r)^2>0$. It therefore suffices to show that $M$ increases strictly from zero to a positive limit. The expression in brackets will then change sign exactly once, from negative to positive.

To verify the required monotonicity, write $M=\bar u(1/\omega)'$. For $x=\theta^2$ introduce the power series
\[
 P(x)=\frac{2\cosh\theta-2-\theta^2}{\theta^4}
     =\sum_{j=0}^\infty a_j x^j,\qquad a_j=\frac{2}{(2j+4)!}.
\]
The formula for $\omega$ gives $1/\omega(\theta)=\theta^2+1/P(\theta^2)$, so
\[
 M(\theta)=2\left(1-\frac{\theta}{e^\theta-1}\right)
                \left[1+(1/P)'(\theta^2)\right].
\]
The first parenthesis increases strictly from zero because $(e^\theta-1)/\theta=\int_0^1 e^{\theta u}\,\dd u$ increases from one. The bracket starts at $1-a_1/a_0^2=3/5$. We show that it is nondecreasing by proving convexity of $1/P$ on $[0,\infty)$.

Since $P>0$, it suffices to check that $2(P')^2-PP''$ has nonnegative coefficients. For $n\ge2$, averaging the summands at $j$ and $n-j$ gives the coefficient of $x^{n-2}$ as
\begin{align*}
 \sum_{j=0}^n[2j(n-j)-j(j-1)]a_j a_{n-j}
 &=3\sum_{j=0}^n\left[j(n-j)-\frac{n(n-1)}6\right]a_j a_{n-j}.
\end{align*}
The average of $j(n-j)$ over $0\le j\le n$ is $n(n-1)/6$. Thus the right-hand side is $3(n+1)$ times the covariance of $j(n-j)$ and $a_j a_{n-j}$ under the uniform law on these indices. Both sequences are symmetric about $n/2$ and increase toward the center. For the second sequence this follows from the decrease of $a_{j+1}/a_j=1/[(2j+5)(2j+6)]$ in $j$. The covariance is nonnegative because twice the covariance equals the mean product of the two differences taken at independent indices, and those differences always have the same weak sign.

Hence $M$ increases strictly from zero. As $\theta\to\infty$, the explicit formulas give $\bar u\sim1/\theta$, $\omega\sim1/\theta^2$ and $\omega'\sim-2/\theta^3$. Thus $M(\theta)\to2$, completing the comparison.
\end{proof}

\subsection{From Critical Contacts to Exactly Two Support Points}
\label{app:contact-localization}\label{app:br-confinement}

The law at the critical multiplier is now known. Weak convergence to this law leaves open the location of a point whose probability tends to zero. Every support point, however small its probability, must be a maximizer of the contact function at height one. The next lemma allows us to follow these maxima as the kernel varies.

\begin{lemma}[Stability of optimal contact functions]\label{lem:optimal-contact-stability}
Fix the source law $\mu$ on a compact interval $S$. Let $q$ be a nonnegative integer and let $k_n,k$ be positive continuous kernels on $S^2$ with continuous derivatives in $y$ through order $q$. Suppose $\partial_y^j k_n\to\partial_y^j k$ uniformly on $S^2$ for $0\le j\le q$. Define
\[
 J_n(Q)=-\E\log\int_S k_n(X,y)Q(\dd y),\qquad
 J(Q)=-\E\log\int_S k(X,y)Q(\dd y).
\]
If $J$ has a unique minimizer $Q_*$, any minimizers $Q_n$ of $J_n$ satisfy $Q_n\rightharpoonup Q_*$, i.e., $\int f\,\dd Q_n\to\int f\,\dd Q_*$ for every continuous $f$ on $S$. The associated contact functions $c_n$ converge to $c_*$ uniformly together with their first $q$ derivatives. Every open neighborhood of $\{y:c_*(y)=1\}$ contains $\supp Q_n$ for all sufficiently large $n$.
\end{lemma}

\begin{proof}
By compactness, every subsequence has a further subsequence along which $Q_n\rightharpoonup Q$ for some law $Q$ on $S$. Along this subsequence let $Z_n(x)=\int k_n(x,y)Q_n(\dd y)$ and $Z(x)=\int k(x,y)Q(\dd y)$. Replacing $k_n$ by $k$ in $Z_n$ costs at most $\sup_{S^2}|k_n-k|$. For the remaining difference, weak convergence gives convergence at each $x$, and uniform continuity of $k$ gives a common modulus of continuity in $x$ for all the integrals. A finite cover of $S$ therefore gives uniform convergence $Z_n\to Z$.

Since $\min_{S^2}k>0$, the normalizing factors are uniformly bounded away from zero for large $n$. Thus $J_n(Q_n)\to J(Q)$, and the same argument for any fixed law $P$ gives $J_n(P)\to J(P)$. Passing to the limit in $J_n(Q_n)\le J_n(P)$ yields $Q=Q_*$. Uniqueness of the subsequential limit gives weak convergence of the full sequence and uniform convergence of $Z_n$ with $Q=Q_*$.

The derivative bounds and the common positive lower bound on the denominators justify differentiation under the expectation. For $0\le j\le q$ we have, uniformly in $y$,
\[
 c_n^{(j)}(y)=\E\!\left[\frac{\partial_y^j k_n(X,y)}{Z_n(X)}\right]
 \longrightarrow \E\!\left[\frac{\partial_y^j k(X,y)}{Z(X)}\right]=c_*^{(j)}(y).
\]
The variation in Appendix~\ref{app:gibbs-channel} applies to any positive continuous kernel. Hence $c_*\le1$ and $c_n=1$ on $\supp Q_n$. On the compact complement of any open neighborhood of the limiting contacts, $c_*$ is bounded strictly below one. Uniform convergence then excludes all support points there for large $n$.
\end{proof}

\begin{proof}[Proof of the support and uniqueness assertions in \Cref{thm:beta-family}]
Fix $\beta$ and consider any sequence $s_n\downarrow s_c$ with $s_n>s_c$. For $k_n(x,y)=e^{-s_n d_\beta(x,y)}$, the first four derivatives in $y$ converge uniformly along with the kernel by joint continuity on a compact set. By \Cref{lem:critical-uniform-contacts,lem:optimal-contact-stability}, any optimal laws $Q_{s_n}$ converge weakly to $\delta_m$ and their contact functions converge to $c_{s_c}$ through the fourth derivative. We use the second derivative when there are two critical contacts and the fourth derivative when there is only one.

For $\beta\ne2$, choose disjoint open intervals about $m$ and $z_\beta$, with closures in the interior of $S$, small enough that $c_{s_c}''$ is bounded above by a negative constant on both. For all large $n$ the support is in their union and $c_{s_n,Q_{s_n}}$ is strictly concave on each interval. Two support points in the same interval would force the contact function to exceed one between them. Thus each interval contains at most one support point.

For $\beta=2$, choose an open interval about $m$ whose closure lies in the interior of $S$ and on which $c_{s_c}^{(4)}$ is bounded above by a negative constant. For large $n$ the whole support lies in this interval and the fourth derivative remains negative there. If $y_1<y_2<y_3$ were support points, each would be an interior maximum of $c_{s_n,Q_{s_n}}$, so its derivative would vanish at all three. Since the three maxima have equal height, Rolle's theorem gives two more zeros of the derivative, one in each gap. Starting with the five distinct zeros
\[
 y_1<\xi_1<y_2<\xi_2<y_3,
\]
successive applications of Rolle's theorem give at least four zeros of the second derivative, three of the third and two of the fourth, a contradiction.

Both arguments give an upper bound of two. A one-point optimal law would have to be $\delta_m$ by $\E Y=m$, but $\delta_m$ is suboptimal for $s>s_c$. Thus the support has exactly two points, one in each of the two intervals when $\beta\ne2$. The conclusion holds for all optimizers throughout some right neighborhood of $s_c$, since otherwise we could have chosen $s_n\downarrow s_c$ and an optimizer violating the bound for every $n$.

If two optimal laws had different supports, convexity of $J_s$ would make their equally weighted mixture optimal. The mixture would have at least three support points, contradicting the upper bound. For a fixed pair of distinct points the probabilities are uniquely determined by $\E Y=m$, so the law is unique.

When $\beta=2$, reflection $x\mapsto2m-x$ preserves the source law and simultaneous reflection of $x,y$ preserves the loss. Reflecting the optimal law therefore gives the same law by uniqueness. Its two points must be $m\pm h_s$ with equal probabilities, where $h_s>0$ is half their distance. Since the interval about $m$ can be arbitrarily small, $h_s\to0$. For $\beta\ne2$, shrinking the two intervals gives locations $y\to m$ and $\zeta\to z_\beta$. The probability $w$ at $\zeta$ satisfies $w=(m-y)/(\zeta-y)\to0$.
\end{proof}

\subsection{The Initial Growth of the Entering Probability}
\label{app:br-perturbation}\label{app:br-incomingmass}

Fix $\beta\ne2$ and abbreviate $z=z_\beta$. The mean constraint leaves two unknowns, the location $\zeta$ near $z$ and its probability $w$. Write
\[
 Q=(1-w)\delta_y+w\delta_\zeta,\qquad
 y=\frac{m-w\zeta}{1-w},\qquad
 \mathcal{C}(s,w,\zeta;r)=c_{s,Q}(r).
\]
The last argument $r$ is the point at which the contact function is evaluated. Because $\zeta$ is an interior support point, the contact function has value one and derivative zero there. Thus
\begin{equation}
 \mathcal{C}(s,w,\zeta;\zeta)=1,\qquad \partial_r \mathcal{C}(s,w,\zeta;\zeta)=0.
 \label{eq:binary-stationarity}
\end{equation}
Here $\partial_r$ differentiates only the last argument, with the law held fixed. At $w=0$ the contact function reduces to $c_s$, so $(s,w,\zeta)=(s_c,0,z)$ solves both equations. The ratio of the two Gibbs factors there is
\[
 R_0=\exp\{s_c[d_\beta(X,m)-d_\beta(X,z)]\}.
\]

\begin{lemma}[Initial probability slope]\label{lem:entering-mass-slope}
For fixed $\beta\ne2$ in \Cref{thm:beta-family}, the optimal location $\zeta$ and probability $w$ extend real analytically to $s_c$ with $\zeta(s_c)=z$ and $w(s_c)=0$. As $s\downarrow s_c$,
\begin{equation}
 w(s)=\gamma_\beta(s-s_c)+O((s-s_c)^2),\qquad
 \gamma_\beta=\frac{d_\beta(z,m)}
 {\Var(R_0)-s_c\phi_\beta''(m)(z-m)^2}>0.
 \label{app:br-massslope}
\end{equation}
\end{lemma}

\begin{proof}
To apply the analytic implicit function theorem, we first extend \eqref{eq:binary-stationarity} to an open neighborhood of $(s_c,0,z)$. The normalizing factor is
\[
 Z_{s,Q}(x)=(1-w)e^{-s d_\beta(x,y)}+w e^{-s d_\beta(x,\zeta)}.
\]
The right-hand side is defined also for small negative $w$. Since $m,z>0$ and $\phi_\beta''(r)=r^{\beta-2}$, the losses are analytic in their reconstruction arguments near $m,z$ and admit holomorphic extensions to small complex disks there. At the base point $Z_{s_c,\delta_m}$ has a positive minimum over $S$. Compactness of $S$ and continuity therefore give a common complex neighborhood of the parameters on which the denominator stays bounded away from zero for every $x\in S$. On a smaller neighborhood the kernel ratios and their derivatives in $r$ have uniformly convergent Taylor series by Cauchy's estimates. Integrating term by term proves real analyticity of the two left-hand sides. Only the equations are extended to negative $w$.

At $w=0$, the two left-hand sides are $c_s(\zeta)$ and $c_s'(\zeta)$. Their derivatives in $\zeta$ at the base point are consequently $c_{s_c}'(z)=0$ and $c_{s_c}''(z)<0$ by \eqref{app:br-contact-curvature}. To compute the other derivatives of the first equation, note that $\log R_0$ is affine in $X$ with slope $t_\beta=s_c[\phi_\beta'(z)-\phi_\beta'(m)]$. Since $\E R_0=c_{s_c}(z)=1$, we have
\[
 R_0=e^{t_\beta X-\Lambda(t_\beta)},\qquad
 \E[XR_0]=\Lambda'(t_\beta)=z,\qquad
 \Var(R_0)=e^{\Lambda(2t_\beta)-2\Lambda(t_\beta)}-1.
\]
The affine loss difference therefore has expectation $d_\beta(z,m)$ under the tilted law $R_0\,\dd\mu$. This gives, at the base point,
\[
 \partial_s\mathcal{C}=\E\!\left[R_0\{d_\beta(X,m)-d_\beta(X,z)\}\right]=d_\beta(z,m).
\]

Varying $w$ affects both weights and the location $y$, with $\partial_w y=m-z$ at $w=0$ and $\zeta=z$. Differentiating the two terms of $Z_{s,Q}$ gives
\[
 \partial_w\log Z_{s,Q}(X)
 =R_0-1-s_c\phi_\beta''(m)(z-m)(X-m).
\]
Since the numerator in $\mathcal{C}(s,w,\zeta;\zeta)$ is independent of $w$, we obtain
\begin{align*}
 \partial_w\mathcal{C}
 &=-\E[R_0\,\partial_w\log Z_{s,Q}(X)]\\
 &=-\E[R_0(R_0-1)]+s_c\phi_\beta''(m)(z-m)\E[(X-m)R_0]\\
 &=-\Var(R_0)+s_c\phi_\beta''(m)(z-m)^2<0.
\end{align*}
Indeed, $\Cov(X,R_0)=z-m$ gives $\Var(R_0)\ge(z-m)^2/V$ by Cauchy--Schwarz, and $s_c\phi_\beta''(m)<1/V$.

The Jacobian of \eqref{eq:binary-stationarity} in $(w,\zeta)$ is lower triangular at $(s_c,0,z)$ with diagonal entries $\partial_w\mathcal{C}$ and $c_{s_c}''(z)$, both negative. The analytic implicit function theorem therefore gives a unique nearby solution $(w(s),\zeta(s))$ through $(0,z)$. The optimal pair satisfies the equations and converges to $(0,z)$ in these coordinates by Appendix~\ref{app:contact-localization}, so it lies on this branch for $s>s_c$ close enough to $s_c$. Differentiating the first equation along the branch gives $w'(s_c)=-\partial_s\mathcal{C}/\partial_w\mathcal{C}$, proving \eqref{app:br-massslope}. Substituting the variance above and $\phi_\beta''(m)=m^{\beta-2}$ gives the formula in \Cref{thm:beta-family}.
\end{proof}

Analyticity and the positive slope give $\zeta=z+O(s-s_c)=z+O(w)$. The mean constraint then gives $y=m-(z-m)w+O(w^2)$. In \eqref{eq:endpoint-saving}, the term $(1-w)d_\beta(y,m)$ is $O(w^2)$ and $w d_\beta(\zeta,m)=w d_\beta(z,m)+O(w^2)$. These estimates give the fixed-loss distortion expansion in Section~\ref{sec:critical-motion}.

\section{The Joint Limit of the Loss and the Multiplier}\label{app:joint-proof}

For fixed $\beta\ne2$, the argument in Appendix~\ref{app:br-perturbation} uses two distinct critical contacts. As $\beta\to2$ they coalesce, and the Jacobian used there becomes singular. To study both parameters together we first locate the moving contact and show that the support still has exactly two points just above the threshold. We then use the sum and product of their displacements to obtain equations that remain regular at coalescence.

\subsection{The Quadratic Contact and Its Displacement as the Loss Varies}
\label{app:joint-contact}

Let $Z=X-m$ be symmetric with convex hull of its support $[-A,A]$, where $0<A<m$. Write $\mu_4=\E Z^4$ and $\kappa_4=\mu_4-3V^2$. To see the roles of the two moment conditions in \Cref{ass:symmetric-subgaussian}, consider half squared error at $s=1/V$. We have
\[
 \log c_{1/V}(m+h)=\log\E e^{hZ/V}-\frac{h^2}{2V},\qquad
 \log\E e^{tZ}=\frac{Vt^2}{2}+\frac{\kappa_4t^4}{24}+O(t^6).
\]
Thus $\kappa_4<0$ gives a strict local maximum at $m$ with fourth derivative $\kappa_4/V^4$ for the contact function. The strict exponential moment bound for $t\ne0$ gives $c_{1/V}(m+h)<1$ everywhere else in the interval. Conversely, it suffices to check the bound for $0<|t|\le A/V$, since the derivative of $\log\E e^{tZ}-Vt^2/2$ is the tilted mean of $Z$ minus $Vt$, which is negative for $t>A/V$. Symmetry covers $t<-A/V$. Hence the global bound is equivalent to $s_c(2)=1/V$ with $m$ as the only critical contact. Strict sub-Gaussianity, equivalent to $s_c(2)=1/V$, requires only $\log\E e^{tZ}\le Vt^2/2$~\cite{arbel2020strict}. Equality at a nonzero $t$ would give a second contact, since tangency implies $\Lambda'(t)=m+Vt$.

A negative fourth cumulant alone allows an earlier transition. For example, take $m>4$ and let $Z$ be symmetric with $\Pr\{|Z|=1\}=119/120$ and $\Pr\{|Z|=4\}=1/120$. Then $V=9/8$ and $\mu_4=25/8<3V^2$, yet $\log\E e^{4Z}\ge16-\log240>8V$. Indeed, the endpoint value $\Lambda^*(m+4)=\log240$ gives $s_c(2)\le(\log240)/8<1/V$ by \eqref{eq:global-threshold}.

For bounded sources, a finite moment comparison often suffices. Suppose $\kappa_4<0$ and choose an integer $N\ge2$ with $A^2\le(2N+1)V$. If $\E Z^{2j}\le(2j)!V^j/(2^j j!)$ for $2\le j\le N$, the same Gaussian moment bounds hold for all $j>N$ by induction, since
\[
 \E Z^{2j+2}\le A^2\E Z^{2j}\le(2j+1)V\E Z^{2j}\qquad(j\ge N).
\]
Comparing the two exponential series as in~\cite[Prop.~3.3]{arbel2020strict} gives strict inequality for every $t\ne0$ because the fourth-order coefficient is strictly smaller. In particular, $A^2\le5V$ allows $N=2$, which requires only the fourth-moment check. For a uniform source $A^2=3V$ and $\mu_4=A^4/5<3V^2$.

We now assume \Cref{ass:symmetric-subgaussian} throughout. Write $\epsilon=\beta-2$, $s_{\mathrm{loc}}(2+\epsilon)=m^{-\epsilon}/V$ and $\tau=s-s_c(2+\epsilon)$. The next lemma determines the scale of the gap between the two multipliers.

\begin{lemma}[Critical multiplier and displacement near $\beta=2$]\label{lem:joint-critical-expansion}
The functions $\epsilon\mapsto s_c(2+\epsilon)$ and $\epsilon\mapsto h_\epsilon$ are real analytic near zero, where $h_0=0$ and, for sufficiently small $\epsilon\ne0$, $m+h_\epsilon$ is the unique critical contact away from $m$. With $d_*=-2V^3/(m\kappa_4)>0$ and $\lambda_*=V^3/(3m^2\kappa_4)<0$, we have $h_\epsilon=d_*\epsilon+O(\epsilon^2)$ and
\begin{equation}
 \frac{s_c(2+\epsilon)}{s_{\mathrm{loc}}(2+\epsilon)}
 =1+\lambda_*\epsilon^2+\frac{d_*^2}{12m^2}\epsilon^3+O(\epsilon^4).
 \label{ext:joint-cubic}
\end{equation}
\end{lemma}

\begin{proof}
To keep the limiting ratio at $h=0$ equal to one for every $\epsilon$, normalize the saving by $g(h)=m^{-\epsilon}d_{2+\epsilon}(m+h,m)$. Since $g(0)=g'(0)=0$ and $g''(h)=(1+h/m)^\epsilon$, we have
\[
 \frac{2g(h)}{h^2}=2\int_0^1(1-t)(1+th/m)^\epsilon\,\dd t.
\]
By \Cref{thm:bregman-criterion}, $s_c/s_{\mathrm{loc}}$ is the minimum over $|h|\le A$ of $W_\epsilon(h)=V\Lambda^*(m+h)/g(h)$, with $W_\epsilon(0)=1$ by continuity.

We first show that all minimizers tend to zero. For $h\ne0$, evaluating \eqref{eq:posterior-cost} at $t=h/V$ gives
\[
 \Lambda^*(m+h)\ge\frac{h^2}{V}-\log\E e^{hZ/V}>\frac{h^2}{2V}.
\]
Hence $W_0(h)>1$ for $h\ne0$. By lower semicontinuity and compactness, the minimum of $W_0$ outside any fixed open neighborhood of zero exceeds one. Since $1+th/m\ge1-A/m>0$ in the integral above, $2g(h)/h^2\to1$ uniformly on $[-A,A]$. Dividing $W_0$ by this factor preserves a positive gap above one outside the neighborhood for small $|\epsilon|$. Every minimizer of $W_\epsilon$ must therefore lie inside it.

Near zero the ratio is jointly real analytic in $(\epsilon,h)$. Indeed, boundedness of $X$ gives analyticity of $\Lambda$, and $\Lambda''(0)=V>0$ gives a local analytic inverse $t_h$ of $\Lambda'(t_h)=m+h$. The identity $(\Lambda^*)'(m+h)=t_h$ then makes $2V\Lambda^*(m+h)/h^2$ analytic across zero with value one. The integral for $2g(h)/h^2$ is jointly analytic for $|h|<m$ and equals one at $h=0$, proving the assertion.

Differentiating the cumulant expansion and inverting $h=Vt_h+\kappa_4t_h^3/6+O(t_h^5)$ gives $t_h=h/V-\kappa_4h^3/(6V^4)+O(h^5)$. Integration and the binomial expansion in the saving integral yield
\begin{align*}
 \frac{2V\Lambda^*(m+h)}{h^2}
 &=1-\frac{\kappa_4h^2}{12V^3}+O(h^4),\\
 \frac{2g(h)}{h^2}
 &=1+\frac{\epsilon h}{3m}
     +\frac{\epsilon(\epsilon-1)h^2}{12m^2}
     +O(|\epsilon|\,|h|^3).
\end{align*}
The perturbation of the denominator starts in total degree two, so its square contributes only to the remainder in
\begin{equation}
 W_\epsilon(h)=1-\frac{\epsilon h}{3m}
       -\frac{\kappa_4h^2}{12V^3}+\frac{\epsilon h^2}{12m^2}
       +O\bigl((|\epsilon|+|h|)^4\bigr).
 \label{eq:joint-window-scale}
\end{equation}
Since $\partial_h^2W_0(0)=-\kappa_4/(6V^3)>0$, $W_\epsilon$ is strictly convex on a fixed interval about zero for small $|\epsilon|$. This interval contains every minimizer by the preceding argument. Applying the analytic implicit function theorem to $\partial_hW_\epsilon(h)=0$ gives a unique analytic minimizer $h_\epsilon$ with $h_0=0$. Differentiation at zero gives
\[
 \left.\frac{\dd h_\epsilon}{\dd\epsilon}\right|_{\epsilon=0}
 =-\frac{\partial_\epsilon\partial_hW_\epsilon(h)|_{(0,0)}}{\partial_h^2 W_0(0)}
 =-\frac{2V^3}{m\kappa_4}=d_* .
\]
In particular, $h_\epsilon\ne0$ for small nonzero $\epsilon$, so \Cref{thm:bregman-criterion} identifies the unique contact away from $m$.

Finally, the quadratic terms in \eqref{eq:joint-window-scale} satisfy
\[
 -\frac{\epsilon h}{3m}-\frac{\kappa_4h^2}{12V^3}
 =\lambda_*\epsilon^2-\frac{\kappa_4}{12V^3}(h-d_*\epsilon)^2.
\]
At $h=h_\epsilon$ the square is $O(\epsilon^4)$, while the cubic term is $d_*^2\epsilon^3/(12m^2)+O(\epsilon^4)$. Substitution gives \eqref{ext:joint-cubic}, and $s_c=s_{\mathrm{loc}}W_\epsilon(h_\epsilon)$ is analytic.
\end{proof}

For the shifted losses of Section~\ref{sec:beta-family}, the same argument applies to $X-c$. The displacement $h$ and centered variable $Z$ are unchanged, and the mean in the formulas is $m-c$.

\subsection{Two-Point Support Just above the Moving Threshold}

The interval of multipliers in \Cref{thm:beta-family} may depend on $\beta$. To obtain one neighborhood for the joint limit, we apply the stability lemma at the quadratic threshold and let both parameters vary in the kernel.

\begin{lemma}[Support near the quadratic threshold]\label{lem:joint-support-scale}
For $(\epsilon,\tau)$ sufficiently close to $(0,0)$, the optimal law is unique. It is $\delta_m$ for $\tau\le0$ and has exactly two support points for $\tau>0$. Along every sequence approaching $(0,0)$ the optimal laws converge weakly to $\delta_m$, and along sequences with $\tau>0$ both points tend to $m$.
\end{lemma}

\begin{proof}
At $(\epsilon,\tau)=(0,0)$ we have $s=1/V$. The strict exponential moment bound leaves only the contact $m$, so $\delta_m$ is uniquely optimal by the argument of Appendix~\ref{app:separated-contact}. Moreover, $c_{1/V}^{(4)}(m)=\kappa_4/V^4<0$ for half squared error.

Now take any sequence $(\epsilon_n,\tau_n)\to(0,0)$, let $s_n=s_c(2+\epsilon_n)+\tau_n$ and choose any optimal laws $Q_n$. Then $s_n\to1/V$ by \Cref{lem:joint-critical-expansion}. The integral formula
\[
 d_{2+\epsilon}(x,y)=(x-y)^2\int_0^1(1-t)[y+t(x-y)]^\epsilon\,\dd t
\]
has $y+t(x-y)\ge m-A>0$ for $x,y\in S$. It follows that $e^{-s d_{2+\epsilon}(x,y)}$ and its first four derivatives in $y$ are jointly continuous in $(s,\epsilon,x,y)$ for parameters in a compact neighborhood of $(1/V,0)$ and $(x,y)\in S^2$. Uniform continuity on this product gives the uniform convergences required by \Cref{lem:optimal-contact-stability}. Hence $Q_n\rightharpoonup\delta_m$, and all support points lie eventually in any prescribed open interval about $m$. We can choose the interval with closure inside $S$ and small enough that the fourth derivative of the limiting contact function is bounded above by a negative constant. The fourth derivatives for $Q_n$ are then negative there for large $n$.

The five-zero argument of Appendix~\ref{app:contact-localization} bounds the support size by two. Since the sequence and the optimizers were arbitrary, the bound holds in a common neighborhood. For $\tau>0$ a singleton would have to be the suboptimal $\delta_m$, so exactly two points occur. As in Appendix~\ref{app:contact-localization}, their support is unique by the mixture argument and their probabilities are fixed by the mean.

At $\tau=0$, \Cref{lem:joint-critical-expansion} gives at most one contact besides $m$, so the mean constraint again gives uniqueness of $\delta_m$. For $\tau<0$, \Cref{thm:bregman-criterion} gives optimality of $\delta_m$. If another optimizer had distortion $D$, \eqref{eq:endpoint-saving} would give $D\le D_{\max}$ and
\[
 s(D_{\max}-D)=I(X;Y)\ge R(D)\ge s_c(2+\epsilon)(D_{\max}-D).
\]
Since $s<s_c(2+\epsilon)$, equality requires $D=D_{\max}$. Then $\E d_{2+\epsilon}(Y,m)=0$ forces $Y=m$ almost surely.
\end{proof}

\subsection{Removing the Singularity When the Support Points Coalesce}
\label{app:joint-limiting-pair}

By \Cref{lem:joint-support-scale} it suffices to minimize $J_s$ over laws with two points near $m$ and mean $m$. The probabilities involve division by the distance between the points. To avoid this denominator, we express the normalizing factor in terms of the moments of the displacement $H=Y-m$ under such a law $Q$.

Write $h_-<0<h_+$ for the two values of $H$ and recall $u=h_-+h_+$ and $v=-h_-h_+$. Both values solve $H^2=uH+v$, and $\E_Q H=0$. Thus the moments $M_j=\E_Q H^j$ obey
\begin{equation}
 M_0=1,\qquad M_1=0,\qquad M_j=uM_{j-1}+vM_{j-2}\quad(j\ge2).
 \label{eq:joint-pair-moments}
\end{equation}
In particular, $v=M_2$ is the variance of the reconstruction and $M_3=uv$. More generally, $M_{n+2}=vP_n(u,v)$, where $P_0=1$, $P_1=u$ and $P_n=uP_{n-1}+vP_{n-2}$ for $n\ge2$. Every moment of order at least two is thus divisible by $v$. We show that the change in the objective has the same property and that the quotient extends analytically to $v=0$.

\begin{lemma}[Expansion of the objective in the support coordinates]\label{lem:joint-binary-objective}
With $s=s_c(2+\epsilon)+\tau$, there is a real-analytic function $G$ near the origin such that $J_s(Q)-J_s(\delta_m)=vG(u,v,\epsilon,\tau)$ for all the above laws with sufficiently small displacements and parameters. At $v=0$ it satisfies
\begin{equation}
 G(u,0,\epsilon,\tau)=\frac{1-c_s(m+u)}{u^2},
 \label{eq:joint-boundary-contact}
\end{equation}
with value $-c_s''(m)/2$ at $u=0$. For $\epsilon=0$, $G$ is even in $u$. As $\rho=|u|+|\epsilon|+\sqrt{|v|}+\sqrt{|\tau|}\to0$,
\begin{equation}
 G(u,v,\epsilon,\tau)=-\frac{\tau}{2}
  -\frac{\kappa_4}{24V^4}(u-d_*\epsilon)^2+\frac{\mu_4}{12V^4}v+O(\rho^3).
 \label{eq:joint-square}
\end{equation}
\end{lemma}

\begin{proof}
We first justify averaging the Taylor series of the kernel over the reconstruction law. For fixed $X=m+Z$ divide the kernel at $m+h$ by its value at $m$ and write
\begin{equation}
 \mathcal{K}(h,Z)=\exp\{s[d_{2+\epsilon}(X,m)-d_{2+\epsilon}(X,m+h)]\}
       =1+\sum_{j=1}^\infty k_j(Z)h^j.
 \label{ext:joint-single}
\end{equation}
The coefficients depend also on $(\epsilon,\tau)$. To see their joint analyticity and control the series uniformly in $Z$, take a disk $|h|\le r_0<m$. In the integral formula for the loss, the argument raised to the power $\epsilon$ has positive real part throughout this disk, so the principal logarithm gives a holomorphic extension in $h,\epsilon$. By \Cref{lem:joint-critical-expansion}, $s$ also has a holomorphic extension for small complex $\epsilon,\tau$. Compactness of the source interval gives a common bound for the ratio on the disk and smaller parameter disks. Cauchy's formula now yields analytic coefficients with $|k_j(Z)|\le C_0 r_0^{-j}$ for some finite $C_0$, uniformly in $Z$ and the parameters.

For $|u|\le r$ and $|v|\le r^2$, the recursion gives $|P_n(u,v)|\le(2r)^n$ by induction, since $r(2r)^{n-1}+r^2(2r)^{n-2}\le(2r)^n$ for $n\ge2$. Choose $2r<r_0$. The two real displacements of any feasible pair in these bounds have magnitude at most $2r$. Averaging \eqref{ext:joint-single} with $X$ fixed and using \eqref{eq:joint-pair-moments} gives
\[
 \frac{Z_{s,Q}(X)}{Z_{s,\delta_m}(X)}
 =\E_Q \mathcal{K}(H,Z)=1+v\mathcal{T},\qquad
 \mathcal{T}=\sum_{n=0}^\infty k_{n+2}(Z)P_n(u,v).
\]
The geometric bound above gives absolute and uniform convergence even for complex coordinates in the stated disks. Taking $r$ smaller if necessary ensures $|v\mathcal{T}|\le1/2$. It follows that
\[
 G(u,v,\epsilon,\tau)=-\E\int_0^1\frac{\mathcal{T}}{1+t v\mathcal{T}}\,\dd t
\]
is analytic, and $vG=-\E\log(1+v\mathcal{T})=J_s(Q)-J_s(\delta_m)$ for real feasible pairs.

At $v=0$, the recursion gives $P_n(u,0)=u^n$, so $u^2\mathcal{T}=\mathcal{K}(u,Z)-1-k_1(Z)u$. Since $k_1(Z)=s m^\epsilon Z$ has mean zero and $\E \mathcal{K}(u,Z)=c_s(m+u)$, taking expectations yields \eqref{eq:joint-boundary-contact}. The value at zero follows from $c_s(m)=1$ and $c_s'(m)=0$. At $\epsilon=0$, reflection of the source and the reconstruction preserves half squared error and sends $(u,v)$ to $(-u,v)$. The two objectives agree by symmetry, giving evenness of $G$ for $v>0$ and hence throughout a neighborhood by analyticity.

We compute the terms in \eqref{eq:joint-square} by first setting $v=\tau=0$. For small $\epsilon\ne0$, $m+h_\epsilon$ is an interior contact at $s_c$. Thus the numerator in \eqref{eq:joint-boundary-contact} and its derivative vanish at $u=h_\epsilon$. Since $h_\epsilon\ne0$, the same is true of $G(u,0,\epsilon,0)$ and its $u$-derivative. These two identities extend to $\epsilon=0$ by continuity. Taylor's formula about $h_\epsilon$ gives
\[
 G(u,0,\epsilon,0)=(u-h_\epsilon)^2
 \int_0^1(1-t)G_{uu}(h_\epsilon+t(u-h_\epsilon),0,\epsilon,0)\,\dd t.
\]
At $\epsilon=0$ the expansion of the quadratic contact gives $1-c_{1/V}(m+u)=-\kappa_4u^4/(24V^4)+O(u^6)$. Thus the integral at $(u,\epsilon)=(0,0)$ equals $-\kappa_4/(24V^4)$. Using $h_\epsilon=d_*\epsilon+O(\epsilon^2)$ yields the square in \eqref{eq:joint-square} with error $O((|u|+|\epsilon|)^3)$.

For the coefficient of $\tau$, set $u=v=\epsilon=0$ in \eqref{eq:joint-boundary-contact}. Since $s=1/V+\tau$, we obtain $G(0,0,0,\tau)=-s(sV-1)/2=-\tau/2+O(\tau^2)$. For the coefficient of $v$, set $u=\epsilon=\tau=0$ and take $v>0$. The pair is $m\pm\sqrt v$ with equal probabilities, so
\[
 vG(0,v,0,0)=\frac{v}{2V}-\E\log\cosh\!\left(\frac{Z\sqrt v}{V}\right)
             =\frac{\mu_4}{12V^4}v^2+O(v^3).
\]
Here $\log\cosh x=x^2/2-x^4/12+O(x^6)$ and $Z$ is bounded. The remaining Taylor terms involving $v$ or $\tau$ are $O((|v|+|\tau|)(|u|+|\epsilon|+|v|+|\tau|))$. This proves \eqref{eq:joint-square}.
\end{proof}

\subsection{Analytic Dependence of the Optimal Support Coordinates}\label{app:joint-branch}

\begin{proof}[Proof of \Cref{thm:joint-limit}]
By \Cref{lem:joint-support-scale}, the optimal law is $\delta_m$ for $\tau\le0$ and has two support points for $\tau>0$ near the origin. In the latter case the points lie on opposite sides of $m$ by the mean constraint, and their coordinates $(u,v)$ tend to $(0,0)$. Conversely, every sufficiently small real $(u,v)$ with $v>0$ gives two opposite-sign roots of $h^2-uh-v=0$ with $m+h$ interior to $S$. The mean constraint gives positive probabilities at these roots. Hence the optimal coordinates are interior to the feasible region in the $(u,v)$ plane.

The objective differs from a constant by $vG$ according to \Cref{lem:joint-binary-objective}. Differentiating in $u$ and $v$ and dividing the first derivative by $v>0$ gives
\begin{equation}
 G_u(u,v,\epsilon,\tau)=0,\qquad
 G(u,v,\epsilon,\tau)+vG_v(u,v,\epsilon,\tau)=0.
 \label{eq:joint-analytic-stationarity}
\end{equation}
Both equations extend analytically to the origin, where $G=G_u=0$ by \eqref{eq:joint-square}. Evenness in $u$ at $\epsilon=0$ also gives $G_{uv}(0)=0$. Thus the Jacobian in $(u,v)$ is
\[
 \begin{pmatrix}G_{uu}(0)&G_{uv}(0)\\G_u(0)&2G_v(0)\end{pmatrix}
 =\begin{pmatrix}-\kappa_4/(12V^4)&0\\0&\mu_4/(6V^4)\end{pmatrix}.
\]
Both diagonal entries are positive. The analytic implicit function theorem gives a unique nearby solution $(u(\epsilon,\tau),v(\epsilon,\tau))$ through the origin. Since the global optimizer for $\tau>0$ approaches the origin in these coordinates and satisfies \eqref{eq:joint-analytic-stationarity}, it must follow this solution. For $\tau<0$ only the analytic continuation of the equations is used.

We now identify the two factors in \eqref{eq:joint-factors}. At $\epsilon=0$, evenness of $G$ makes $(-u,v)$ a solution whenever $(u,v)$ is one. Local uniqueness implies $u(0,\tau)=0$. At $\tau=0$, \eqref{eq:joint-boundary-contact} gives $G=G_u=0$ at $(u,v)=(h_\epsilon,0)$ because the contact at $m+h_\epsilon$ has height one and derivative zero for $\epsilon\ne0$. The identities hold at $\epsilon=0$ by continuity. Uniqueness then gives
\[
 u(\epsilon,0)=h_\epsilon,\qquad v(\epsilon,0)=0.
\]
The power series for $u$ and $v$ therefore factor as $u=\epsilon a(\epsilon,\tau)$ and $v=\tau b(\epsilon,\tau)$ with $a,b$ analytic. By \Cref{lem:joint-critical-expansion}, $a(0,0)=d_*$. Differentiating the second equation of \eqref{eq:joint-analytic-stationarity} in $\tau$ at the origin gives $G_\tau(0)+2G_v(0)b(0,0)=0$, so
\[
 b(0,0)=-\frac{G_\tau(0)}{2G_v(0)}=\frac{3V^4}{\mu_4}=b_*.
\]
As $d_*,b_*>0$, both factors remain positive in a common neighborhood.
\end{proof}

\subsection{The Probability Transition on the Scale of the Threshold Gap}\label{app:joint-paths}

For $\tau>0$ the two displacements are the roots $h_\pm=(u\pm\sqrt{u^2+4v})/2$. Solving $p_-+p_+=1$ and $p_-h_-+p_+h_+=0$ gives
\[
 p_-=\frac{h_+}{h_+-h_-},\qquad p_+=\frac{-h_-}{h_+-h_-},\qquad
 p_+-p_-=-\frac{u}{\sqrt{u^2+4v}}.
\]
Since $u=\epsilon a(\epsilon,\tau)$ with $a>0$, the smaller mass is $p_+$ for $\epsilon>0$ and $p_-$ for $\epsilon<0$. At $\epsilon=0$ the two masses are equal. For $\epsilon\ne0$, taking the smaller of the two probabilities gives $w=F(4v/u^2)$ as in \eqref{eq:joint-mass}. At fixed nonzero $\epsilon$ the identities $u(\epsilon,0)=h_\epsilon$, $v(\epsilon,\tau)=\tau b(\epsilon,\tau)$ and $F'(0)=1/4$ yield
\[
 w'(s_c+)=\frac{b(\epsilon,0)}{h_\epsilon^2}.
\]

To control all joint paths, let $q=4b_*\tau/(d_*^2\epsilon^2)$. Analyticity and positivity of the factors give $4v/u^2=q[1+O(|\epsilon|+\tau)]$. The error remains small in relative terms after applying $F$, even for $q$ near zero, since
\[
 0<\frac{qF'(q)}{F(q)}
   =\frac{\sqrt{1+q}+1}{2(1+q)}\le1\qquad(q>0).
\]
Indeed, applying the mean value theorem to $x\mapsto\log F(e^x)$ bounds $|\log(w/F(q))|$ by $|\log((4v/u^2)/q)|$. Exponentiating gives $w=F(q)[1+O(|\epsilon|+\tau)]$ uniformly over $q>0$.

If $\tau/\epsilon^2\to0$, then $F(q)\sim q/4$, so $w\sim b_*\tau/(d_*^2\epsilon^2)$. If $\tau/\epsilon^2$ tends to a positive finite value, the two masses approach unequal positive limits along each fixed sign of $\epsilon$. If $\tau/\epsilon^2\to\infty$, then $u=o(\sqrt v)$ and $h_\pm\sim\pm\sqrt{b_*\tau}$ with $p_\pm\to1/2$. Thus taking $\tau\downarrow0$ first at fixed $\epsilon\ne0$ gives limiting smaller mass zero, whereas taking $\epsilon\to0$ first at fixed small $\tau>0$ gives one half. In both orders the reconstruction law tends weakly to $\delta_m$.

The scale $\epsilon^2$ also appears in the threshold gap. By \eqref{ext:joint-cubic} and $s_{\mathrm{loc}}=m^{-\epsilon}/V$,
\[
 s_{\mathrm{loc}}-s_c
 =\frac{V^2}{3m^2|\kappa_4|}\epsilon^2+O(|\epsilon|^3).
\]
Consequently, for $T=\tau/(s_{\mathrm{loc}}-s_c)$,
\[
 q=\frac{4b_*}{d_*^2}\frac{V^2}{3m^2|\kappa_4|}\,T[1+O(|\epsilon|)]
   =\frac{|\kappa_4|}{\mu_4}\,T[1+O(|\epsilon|)].
\]
This proves \eqref{eq:joint-general-mass} for any $T\to T_0\in[0,\infty]$. For a uniform source, $\kappa_4=-2A^4/15$ and $\mu_4=A^4/5$, yielding the curve $F(2T_0/3)$ in Fig.~\ref{fig:crossover-main}.

The cubic term in \eqref{ext:joint-cubic} decides on which side of the threshold a path lies when the quadratic terms agree. In fact, for $s=s_{\mathrm{loc}}(1+\lambda\epsilon^2)$ with fixed $\lambda$,
\[
 \tau=s_{\mathrm{loc}}\left[(\lambda-\lambda_*)\epsilon^2
       -\frac{d_*^2}{12m^2}\epsilon^3+O(\epsilon^4)\right].
\]
For $\lambda<\lambda_*$ the path lies below threshold, while for $\lambda>\lambda_*$ it lies above with $\tau/\epsilon^2\to(\lambda-\lambda_*)/V$. At $\lambda=\lambda_*$ the path lies below threshold for $\epsilon>0$ and above for $\epsilon<0$, in the latter case with $\tau/\epsilon^2\to0$.

\section{The Rate at Prescribed Distortion in the Joint Limit}\label{app:prescribed-proof}

The probability slope in Appendix~\ref{app:joint-paths} grows like $b_*/(d_*^2\epsilon^2)$ as $\epsilon\to0$. At the same time the displacement $h_\epsilon$ is of order $\epsilon$, so the saving per occurrence of the entering point is of order $\epsilon^2$. We show that their product has a positive analytic extension and use it to pass from a prescribed multiplier to a prescribed distortion.

\begin{proof}[Proof of \Cref{cor:joint-rate}]
For $\tau>0$ near the origin let $Q$ be the unique optimal law in \Cref{thm:joint-limit} and let $D$ denote its achieved distortion. Write $H=Y-m$ as in Appendix~\ref{app:joint-limiting-pair}. The normalized saving has the expansion
\[
 m^{-\epsilon}d_{2+\epsilon}(m+h,m)=\sum_{j=2}^\infty g_j(\epsilon)h^j,
 \qquad g_2(\epsilon)=1/2.
\]
Averaging with respect to $Q$ and using \eqref{eq:endpoint-saving} and \eqref{eq:joint-pair-moments} gives
\begin{equation}
 \Delta=D_{\max}-D=vC(u,v,\epsilon),\qquad
 C(u,v,\epsilon)=m^\epsilon\sum_{n=0}^\infty g_{n+2}(\epsilon)P_n(u,v).
 \label{ext:joint-gain}
\end{equation}
The saving is analytic in $h$ on the disk $|h|<m$ for small complex $\epsilon$. The same Cauchy estimates and polynomial bound as in the proof of \Cref{lem:joint-binary-objective} give local uniform convergence and joint analyticity of $C$. In particular, $C(0,0,0)=1/2$. Since $P_n(u,0)=u^n$, we have
\[
 C(u,0,\epsilon)=\frac{d_{2+\epsilon}(m+u,m)}{u^2}
      =\int_0^1(1-t)(m+tu)^\epsilon\,\dd t,
\]
where the integral gives the value $m^\epsilon/2$ at $u=0$.

Substitute $u=\epsilon a(\epsilon,\tau)$ and $v=\tau b(\epsilon,\tau)$ from \Cref{thm:joint-limit}. The map $\tau\mapsto\Delta$ extends analytically through zero, and its derivative there is
\[
 K_{2+\epsilon}=b(\epsilon,0)C(h_\epsilon,0,\epsilon),\qquad
 K_2=b_*/2=\frac{3V^4}{2\mu_4}.
\]
Thus $K_{2+\epsilon}$ is analytic and bounded away from zero for small $|\epsilon|$. When $\epsilon\ne0$, the derivative of $w$ in Appendix~\ref{app:joint-paths} gives
\[
 K_\beta=\frac{b(\epsilon,0)}{h_\epsilon^2}d_\beta(m+h_\epsilon,m)
        =w'(s_c+)d_\beta(m+h_\epsilon,m).
\]
For the uniform source, $m+h_\epsilon=z_\beta$ and $w'(s_c+)=\gamma_\beta$, giving the analytic continuation of $\alpha_\beta\gamma_\beta$ from Section~\ref{sec:critical-motion}.

Since $K_2>0$, the analytic inverse function theorem applied to $(\epsilon,\tau)\mapsto(\epsilon,\Delta)$ gives a single analytic inverse near $(0,0)$. For every sufficiently small $\Delta>0$ and $|\epsilon|$ small, this inverse has $\tau>0$ and yields the multiplier
\[
 s(\epsilon,\Delta)=s_c(2+\epsilon)+\tau(\epsilon,\Delta)
 =s_c(2+\epsilon)+\frac{\Delta}{K_{2+\epsilon}}+O(\Delta^2).
\]
The error is uniform because the second derivative in $\Delta$ is bounded on a smaller closed rectangle about the origin.

To see why integrating this multiplier gives the rate, fix $\epsilon$ and write $r_\epsilon(\Delta)=R(D_{\max}-\Delta)$. The channel minimizing the Lagrangian at $s=s(\epsilon,\Delta)$ attains the prescribed distortion. Any channel at that distortion or below with smaller information would lower the Lagrangian. Hence the minimizing channel attains $r_\epsilon(\Delta)$, and comparison with channels feasible at another reduction $\Delta'$ gives
\[
 r_\epsilon(\Delta')\ge r_\epsilon(\Delta)
       +s(\epsilon,\Delta)(\Delta'-\Delta).
\]
In particular, every minimizer at the prescribed distortion must attain the distortion constraint with equality and minimize the same Lagrangian, since $s>0$. This proves uniqueness of the optimal law at that distortion.

For $0<\Delta<\Delta'$ small, applying the inequality in both directions gives
\[
 s(\epsilon,\Delta)\le
 \frac{r_\epsilon(\Delta')-r_\epsilon(\Delta)}{\Delta'-\Delta}
 \le s(\epsilon,\Delta').
\]
Continuity of the multiplier gives $r_\epsilon'(\Delta)=s(\epsilon,\Delta)$. The supporting inequality at $\Delta'=0$ also gives $0\le r_\epsilon(\Delta)\le s(\epsilon,\Delta)\Delta$. Thus $r_\epsilon$ is continuous at zero, and integration yields
\begin{equation}
 R(D_{\max}-\Delta)
 =s_c(2+\epsilon)\Delta+\frac{\Delta^2}{2K_{2+\epsilon}}+O(\Delta^3)
 \label{ext:joint-rate-inverse}
\end{equation}
uniformly in the stated neighborhood.

Finally, let $\Delta=m^\epsilon\epsilon^2\delta$ for fixed $\delta>0$ and $\epsilon\ne0$. Then $\tau/\epsilon^2\to\delta/K_2$, so $u/\epsilon\to d_*$ and $v/\epsilon^2\to b_*\delta/K_2=2\delta$. The scaled displacements are the roots of $x^2-(u/\epsilon)x-v/\epsilon^2=0$. They converge as an unordered pair to the roots $x_-<0<x_+$ of $x^2-d_*x-2\delta=0$, since division by a negative $\epsilon$ reverses their order. The probabilities at the negative and positive scaled roots tend to $x_+/(x_+-x_-)$ and $-x_-/(x_+-x_-)$, respectively, by the zero mean of $H/\epsilon$. Subtracting the linear term in \eqref{ext:joint-rate-inverse} and dividing by $\epsilon^4$ gives $\delta^2/(2K_2)=\mu_4\delta^2/(3V^4)$ in the limit, proving \eqref{eq:joint-rate}.
\end{proof}

\section{Uniqueness at Threshold, Entry Monotonicity, and Numerical Evaluation}
\label{app:br-motion}

We first establish uniqueness at the threshold for sources with at least three support points, even when several contacts occur away from the mean. We then return to the uniform source to determine how the entering point moves as $\beta$ varies and to compute the curves in Figs.~\ref{fig:first-branches} and~\ref{fig:crossover-main}.

\subsection{Uniqueness at Threshold with Several Critical Contacts}\label{app:threshold-uniqueness}

When there is at most one contact besides $m$, the mean constraint determines the law at $s_c$. With contacts on both sides of $m$, optimality imposes the additional requirement that the normalizing factors agree on the source support.

\begin{proposition}[Uniqueness at $s_c$ for sources with at least three support points]
\label{prop:threshold-law-unique}
Under \Cref{ass:source-loss}, if $\supp\mu$ contains at least three points, then $\delta_m$ is the unique optimal output law at $s=s_c$.
\end{proposition}

\begin{proof}
Let $Q$ be any optimal law at $s_c$. By \Cref{thm:bregman-criterion} and convexity of $J_{s_c}$, the midpoint of $Q$ and $\delta_m$ is also optimal. Since the normalizing factor is affine in the law, strict convexity of $-\log$ forces $Z_{s_c,Q}(x)=Z_{s_c,\delta_m}(x)$ for $\mu$-almost every $x$. Otherwise the midpoint would give a strictly smaller objective. Continuity extends equality to all $x\in\supp\mu$, so
\[
 \frac{Z_{s_c,Q}(x)}{Z_{s_c,\delta_m}(x)}
  =\int_S e^{s_c[d_\phi(x,m)-d_\phi(x,y)]}\,Q(\dd y)=1,
 \qquad x\in\supp\mu .
\]
For $y\ne m$ the exponent is affine in $x$ with nonzero slope $s_c[\phi'(y)-\phi'(m)]$. The integrand is then strictly convex in $x$, and for $y=m$ it is constant. If $Q(\{m\})<1$, the integral is strictly convex, so at the middle of any three ordered source values it lies strictly below the chord joining the other two. All three values equal one, a contradiction.
\end{proof}

\subsection{How the Entry Distance and Relative Threshold Vary with the Loss}\label{app:entry-monotonicity}

For a uniform source, \Cref{thm:beta-family} determines the side of entry and \Cref{lem:joint-critical-expansion} gives the leading displacement near $\beta=2$. We now follow the same minimizing point over each entire half-line of loss parameters.

\begin{proposition}[Monotonicity of entry distance and relative threshold]
\label{prop:entry-distance-monotonicity}
Let $X\sim\Unif[m-A,m+A]$ with $0<A<m$. Fix $\sigma\in\{-1,1\}$ and write $\beta=2+\sigma p$ with $p>0$. As $p$ increases from $0$ to $\infty$, the entry distance $r(p)=|z_\beta-m|$ increases strictly from $0$ to $A$, and $s_c/s_{\mathrm{loc}}$ decreases strictly.
\end{proposition}

\begin{proof}
For $0<r<A$, use the information cost $J(r)=\Lambda^*(m+r)$ of Appendix~\ref{app:uniform-tilt}. To remove the common scale of the loss and threshold, define the normalized saving
\[
 B_p(r)=m^{-\sigma p}d_{2+\sigma p}(m+\sigma r,m)
       =r^2\int_0^1(1-u)e^{p\ell(u,r)}\,\dd u,\qquad
 \ell(u,r)=\sigma\log(1+\sigma ur/m).
\]
Since $s_{\mathrm{loc}}=m^{-\sigma p}/V$, the minimum of $\mathcal{L}(r,p)=\log[VJ(r)/B_p(r)]$ is $\log(s_c/s_{\mathrm{loc}})$ and occurs at $r(p)$. At this point $\mathcal{L}_r=0$ and $\mathcal{L}_{rr}>0$ by \Cref{lem:critical-uniform-contacts}. The implicit function theorem gives $r'(p)=-\mathcal{L}_{rp}/\mathcal{L}_{rr}$, so the sign of $r'(p)$ is that of $\partial_p\partial_r\log B_p(r)$.

Let $U$ have density proportional to $(1-u)e^{p\ell(u,r)}$ on $[0,1]$, and denote expectation and covariance under this law by $\E_{r,p}$ and $\Cov_{r,p}$. Differentiating the integral and its normalizing factor yields
\begin{align*}
 \partial_r\log B_p(r)&=\frac2r+p\,\E_{r,p}\ell_r(U,r),\\
 \partial_p\partial_r\log B_p(r)
  &=\E_{r,p}\ell_r(U,r)
     +p\,\Cov_{r,p}(\ell_r(U,r),\ell(U,r)).
\end{align*}
Here $\ell_r(u,r)=u/(m+\sigma ur)>0$ for $u>0$. Both $\ell_r$ and $\ell$ increase with $u$, so their increments between independent copies of $U$ have a nonnegative product. Its expectation equals twice the covariance, which is therefore nonnegative. Thus $r'(p)>0$. Along the minimizing curve, $\mathcal{L}_r=0$ also gives
\[
 \frac{\dd}{\dd p}\log\frac{s_c}{s_{\mathrm{loc}}}
  =\mathcal{L}_p(r(p),p)=-\E_{r(p),p}\ell(U,r(p))<0
\]
because $\ell(u,r)>0$ for $u,r>0$ for either choice of $\sigma$.

As $p\downarrow0$, \Cref{lem:joint-critical-expansion} gives $r(p)\to0$. To find the other limit, write the stationarity equation at $r=r(p)$ as
\[
 \frac{J'(r)}{J(r)}-\frac2r
 =p\,\E_{r,p}\frac{U}{m+\sigma Ur}\ge\frac{p}{3(m+A)}.
\]
Indeed, the density $2(1-u)$ has mean $1/3$, and weighting it by the increasing function $e^{p\ell(u,r)}$ can only increase the mean, again by nonnegative covariance. Since $r(p)\ge r(1)>0$ for $p\ge1$, the left-hand side would stay bounded if the increasing $r(p)$ had a limit strictly below $A$. The lower bound therefore forces $r(p)\uparrow A$.
\end{proof}

For $X\sim\Unif[1,3]$, \Cref{lem:joint-critical-expansion} gives $z_\beta-m\sim5(\beta-2)/18$ and $1-s_c/s_{\mathrm{loc}}\sim5(\beta-2)^2/216$ as $\beta\to2$. Fig.~\ref{fig:critical-motion} compares these approximations with the values computed from \eqref{eq:beta-entry-root}.

\begin{figure}[htb]
 \centering
 \includegraphics[width=0.41\linewidth]{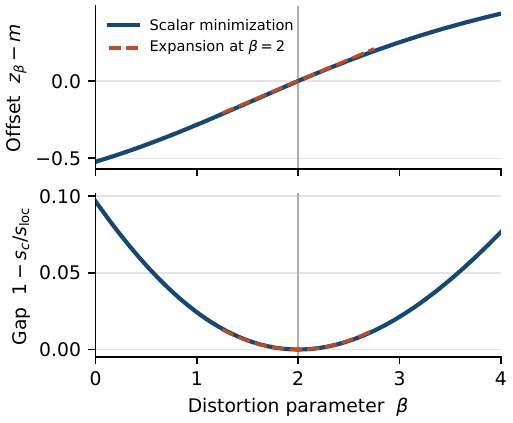}
 \caption{Variation of the first support transition across $\beta$ for $X\sim\Unif[1,3]$. Solid curves show the signed entry offset $z_\beta-m$ (top) and relative threshold gap $1-s_c/s_{\mathrm{loc}}$ (bottom); dashed curves plot the leading expansions $5(\beta-2)/18$ and $5(\beta-2)^2/216$ around $\beta=2$.}
 \label{fig:critical-motion}
\end{figure}

\subsection{Computing the Entry Location and the Low-Rate Support}
\label{app:entry-and-branch-computation}

For $\beta\ne2$, the entry location can be computed before $s_c$ is known. Evaluating the two integrals in \eqref{eq:beta-entry-root} at $z=z(t)$ gives
\[
 \frac{\int_m^z x^{\beta-1}\,\dd x}{\int_m^z x^{\beta-2}\,\dd x}
 =\begin{cases}
 \displaystyle\frac{\beta-1}{\beta}\,
 \frac{z^\beta-m^\beta}{z^{\beta-1}-m^{\beta-1}},
     &\beta\notin\{0,1\},\\[3pt]
 \displaystyle\frac{\log(z/m)}{1/m-1/z}, &\beta=0,\\[3pt]
 \displaystyle\frac{z-m}{\log(z/m)}, &\beta=1.
 \end{cases}
\]
For \Cref{tab:first-locations} we solve \eqref{eq:beta-entry-root} by bisection on a sign-changing bracket with $t(\beta-2)>0$. The unique root gives
\begin{equation}
 z_\beta=\Lambda'(t_\beta),\qquad
 s_c=\frac{t_\beta}{\int_m^{z_\beta}x^{\beta-2}\,\dd x}.
 \label{eq:numerical-tilt}
\end{equation}
The initial slope then follows from \eqref{app:br-massslope} and $\Var(R_0)=e^{\Lambda(2t_\beta)-2\Lambda(t_\beta)}-1$. For example, on $[1,3]$ at $\beta=0$, the bracket $[-2,-1]$ gives $t_0\simeq-1.91881227$, $z_0\simeq1.47711750$ and $s_c\simeq10.84110158$.

For half squared error, the unknown is the distance $h_s$ from either reconstruction point to the mean. Write $h=h_s$ and $Z=X-m$. At the equiprobable pair $m\pm h$, the Gibbs channel of \Cref{lem:output-contact} gives
\[
 \Pr\{Y=m+h\mid X\}
 =\frac{e^{-s(Z-h)^2/2}}{e^{-s(Z-h)^2/2}+e^{-s(Z+h)^2/2}}
 =\frac{1+\tanh(shZ)}{2}.
\]
By the posterior mean condition, $\E[Z\mid Y=m+h]=h$. Multiplying by $\Pr\{Y=m+h\}=1/2$ and conditioning first on $X$ gives
\[
 \frac h2=\E[Z\mathbf1_{\{Y=m+h\}}]
 =\frac12\E[Z(1+\tanh(shZ))].
\]
Since $\E Z=0$, we obtain $h=\E[Z\tanh(shZ)]$. For $h>0$ we can divide by $h$. The power series of $\tanh$ converges uniformly for $s$ near $s_c=1/V$ and $h$ sufficiently small because $Z$ is bounded. The resulting equation is analytic in $(s,h^2)$ and reads
\[
 0=sV-1-\frac{s^3\mu_4}{3}h^2+O(h^4),\qquad
 \mu_4=\E Z^4.
\]
At $(1/V,0)$ the derivative in $h^2$ is $-\mu_4/(3V^3)<0$. The implicit function theorem gives an analytic solution with derivative $3V^4/\mu_4$ in $s$ there. Using $V=A^2/3$ and $\mu_4=A^4/5$ yields
\begin{equation}
 h_s^2=\frac{3V^4}{\mu_4}(s-s_c)+O((s-s_c)^2)
      =\frac{5A^4}{27}(s-s_c)+O((s-s_c)^2).
 \label{app:br-splitradius}
\end{equation}
For the loss $(x-y)^2$ the same law is obtained at multiplier $s/2$.

To recover the two fixed-loss rate expansions, use $\Delta=h_s^2/2$ for half squared error and the last paragraph of Appendix~\ref{app:br-perturbation} for $\beta\ne2$. In each case $\Delta$ on the optimal branch is analytic in $s$ at $s_c$ with positive derivative. The local inverse therefore gives
\[
 s(\Delta)=s_c+
 \begin{cases}
 \displaystyle\frac{54}{5A^4}\Delta+O(\Delta^2), &\beta=2,\\[3pt]
 \displaystyle\frac{\Delta}{\alpha_\beta\gamma_\beta}+O(\Delta^2),&\beta\ne2.
 \end{cases}
\]
The supporting-line argument in Appendix~\ref{app:prescribed-proof} applies for each fixed $\beta$, so integration from zero gives the quadratic-loss formula of Section~\ref{sec:critical-motion} and \eqref{eq:endpoint-separated}. Since $s(\Delta)>0$, the rate increases continuously from zero. The unique optimal laws on these branches therefore cover all sufficiently small positive rates.

For fixed $\beta\ne2$ and small $s-s_c>0$, one can initialize the contact equations with mass $p=\gamma_\beta(s-s_c)$ at $z_\beta$ and the remaining mass at $(m-pz_\beta)/(1-p)$ to preserve the mean. For Itakura--Saito distortion on $[1,3]$, solving the equations gives $w=0.06973$ and $0.15345$ at $s/s_c=1.05$ and $1.15$, respectively. The linear approximation gives $0.08599$ and $0.25798$ at the same multipliers.

For Fig.~\ref{fig:first-branches} we used $83$ multipliers for each loss over $0.9\le s/s_c\le1.2$. Above threshold we solved the scalar equation for $h$ at $\beta=2$ and the two contact equations at $\beta=0$. For a pair with probability $w$ at $\zeta$ and $1-w$ at $y$, the implementation uses $c_{s,Q}(\zeta)-c_{s,Q}(y)$ and $c_{s,Q}'(\zeta)/(s\phi_\beta''(\zeta))$ as residuals. Indeed, $(1-w)c_{s,Q}(y)+wc_{s,Q}(\zeta)=1$ makes equality of the contact values equivalent to both values being one.

We solved the equations with $96$-point Gauss--Legendre quadrature. An independent $128$-point rule gave residuals below $9\times10^{-15}$ for the contact values minus one and the normalized derivatives at the support points. To check the inequality between these points and up to both endpoints of $[1,3]$, we used composite Simpson quadrature on $4096$ subintervals in $x$ and adaptive subdivision in $t=s\phi_\beta'(y)$. In this coordinate, \eqref{eq:contact} gives
\[
 \log c_{s,Q}(y)=
 \log\E\!\left[\frac{e^{tX-s\phi_\beta(X)}}{Z_{s,Q}(X)}\right]
 -s[y\phi_\beta'(y)-\phi_\beta(y)].
\]
The first term is convex in $t$, and the subtracted function has second derivative $1/[s\phi_\beta''(y)]$. On a cell of length $\ell$ in $t$, the chord bound for the first term therefore bounds $\log c_{s,Q}$ by its larger endpoint value plus $\ell^2\max_y[1/(s\phi_\beta''(y))]/8$. With the numerically evaluated endpoints this gave an estimated upper bound of $2\times10^{-8}$ on the maximum excess of $c_{s,Q}$ over one across the sampled multipliers. For the nine markers in Fig.~\ref{fig:crossover-main} we solved the same two-point equations at $\beta=1.9$ and $2.1$ using each loss's own value of $s_c$.

\fi

\end{document}